\documentclass[pre,twocolumn,superscriptaddress,nobibnotes,notitlepage,nofootinbib]{revtex4-2}
\usepackage{amsfonts}
\usepackage{amssymb}
\usepackage{amsmath}    \usepackage{graphicx}   \usepackage{verbatim}   \usepackage[]{cancel}
\usepackage{color}      \usepackage{xcolor,colortbl}
\usepackage{subfigure}  \usepackage{hyperref} 
\usepackage{hyphenat}
\usepackage{comment}
\usepackage[utf8]{inputenc}
\usepackage[english]{babel}
\usepackage{float}
\usepackage{longtable} 
\usepackage{adjustbox}
\usepackage[graphicx]{realboxes}
\usepackage{tikz}
\usepackage{comment}
\usepackage[normalem]{ulem}

\usepackage{enumitem}      \usepackage{ragged2e}      \usepackage{etoolbox}      



\newcommand{\eref}[1]{Eq.~(\ref{#1})} \newcommand{\sref}[1]{Sec.~\ref{#1}}

\newcommand{\fref}[1]{Fig.~\ref{#1}}  

\usepackage{siunitx} 
\begin{document}
\title{Comparing different physics fields using statistical linguistics}

\author{María Fernanda Sánchez-Puig} 
\affiliation{Facultad de Ciencias, Universidad Nacional Autónoma de México, Mexico City, Mexico.} 
\affiliation{Instituto de Física Interdisciplinar y Sistemas Complejos, Universidad de las Islas Baleares, Palma de Mallorca, España.
}

\author{Carlos Gershenson}
\affiliation{
School of Systems Science and Industrial Engineering, Binghamton University, Binghamton, USA}

\author{Carlos Pineda} 
\affiliation{Instituto de Física, Universidad Nacional Autónoma de México, Mexico City, Mexico} 
\affiliation{Vienna Center for Quantum Science and Technology, Atominstitut, TU Wien, 1020 Vienna, Austria}

\date{October 22, 2026}

\begin{abstract} The large digital archives of the American Physical Society (APS) offer an
opportunity to quantitatively analyze the structure and evolution of scientific
communication. In this paper, we perform a comparative analysis of the language
used in eight APS journals (\textit{Phys. Rev. A, B, C, D, E, Lett., X, Rev.
Mod. Phys.}) using methods from statistical linguistics. We study word rank
distributions (from monograms to hexagrams), finding that they are consistent
with Zipf's law. We also analyze rank diversity over time, which follows a
characteristic sigmoid shape. To quantify the linguistic similarity
between journals, we use the Rank-Biased Overlap (RBO) distance, comparing the
journals not only to each other, but also to corpora from Google Books and
Twitter (now X). This analysis reveals that the most significant differences emerge
when focusing on content words rather than the full vocabulary. By identifying
the unique and common content words for each specialized journal, we develop an
article classifier that predicts a paper's journal of origin based on its
unique word distribution. This classifier uses a proposed ``importance factor''
to weigh the significance of each word. Finally, we analyze the frequency of
mention of prominent physicists and compare it to their cultural recognitions
ranked in the Pantheon dataset, finding a low correlation that highlights the
context-dependent nature of scientific fame. These results demonstrate that
scientific language itself can serve as a quantitative window into the
organization and evolution of science.
\end{abstract} \maketitle
\section{Introduction} 

The digital age has produced a large repository of scientific knowledge,
creating a larger collection of information than ever before. Decades of
research across many disciplines now exist in digital libraries, forming a
complex and massive corpus. This opens the door not only to finding specific
results, but also to studying how science itself is structured and
evolves~\cite{Wang2021}. Traditionally, the study of science and the
relationships between its different fields have been based on citation and
authorship data. These methods are useful to show which articles are
influential, how researchers collaborate, and how research trends rise and
fall~\cite{leydesdorff2013scientometrics, Singh2022, Derek1965, Small1973,
Fortunato2018, Wuchty2007, Redner2005, Uzzi2013}. However, they mainly focus on
the metadata around scientific texts, not on the texts themselves. They reveal
connections between sources of knowledge, but say little about the
knowledge inside them.
A complementary line of research has attempted to bridge this gap by studying
how ideas propagate through citation networks, revealing how concepts spread
and persist in the literature~\cite{Kuhn2014}. While such approaches capture
the dynamics of idea transmission, they still rely on the structure of
citations rather than on the linguistic content itself.
Advances in computational linguistics, from rule-based methods to statistical
and machine learning models, have created powerful tools that are now widely
used in language technology~\cite{Church2021, Brown1990, Berger1996,
Sutskever2014, Mikolov2013, bahdanau2016, Kaswani2017, Devlin2019, Brown2020}.
Although these methods are well established for the general language, their use
in the specialized language of science is still developing. Science is not a
single system; it is a collection of communities, each with its own core ideas,
methods, and vocabulary.

In the last century, the field of physics experienced rapid growth and an
increasingly multidisciplinary environment, as well as developing internal
subdisciplines~\cite{Sinatra2015}. 
Each scientific community develops its own dialect within the shared language
of science. For example, the vocabulary of a high-energy physicist, focused on
quarks and gauge fields, is measurably different from that of a condensed
matter physicist discussing magnetism and phase transitions. This paper addresses
the problem of how to capture and compare these scientific dialects
quantitatively. We argue that by applying statistical linguistics directly to
the full text of scientific articles, we can better understand the language
researchers use to communicate ideas. 
This allows us to go beyond citation counts and explore the language that
defines, distinguishes, and connects scientific fields, creating a unique
``linguistic fingerprint'' for each discipline.

This effort builds on a tradition of quantitative language analysis, which
began in the 1930s with the work of George Kingsley Zipf, who discovered that
the frequency of words is inversely proportional to their rank~\cite{zipf}. This
relationship, now known as Zipf’s law, revealed that language has a predictable
statistical structure and established that it follows quantitative principles.
Subsequent work has shown that these statistical regularities extend beyond
static distributions. Large-scale studies of language have revealed that word
usage follows universal dynamical patterns, characterized by a stable core
vocabulary and a fluctuating set of rare and innovative words, as well as
scaling laws governing their temporal variability~\cite{Petersen2012,
10.1098/rsif.2014.0378, Cocho2015}. These results suggest that language behaves
as a complex system with both stability and innovation, where frequent words
provide a common communicative backbone while less frequent terms encode
novelty and specialization.
Similar rank-based analyzes have been applied to many other complex
systems~\cite{Ferrericancho2001, Montemurro2001567, newman2005power,
batty2006rank, 1367-2630-13-4-043004, deng2012universal, blumm2012dynamics,
1367-2630-15-9-093033, Bettencourt2013, west2018scale}. Modern full-text
analysis has built on this foundation with methods such as coword analysis to
identify thematic content~\cite{Callon1983, DONTHU2021285} or map the
relationships between keywords~\cite{Lin2022}. In addition, in areas such as
topic modeling, algorithms such as Latent Dirichlet Allocation (LDA) are used
to automatically discover the main research ``topics'' within a corpus of
text~\cite{Blei2003}. More advanced methods like Word2Vec or BERT, trained in
massive scientific corpora, create mathematical representations of words based
on their context~\cite{Arseniev2024}. 
All of these methods have been used to explore large datasets, including the Google Books $N$-gram corpus~\cite{Michel14012011, Perc07122012, petersen2012languages, 10.1371/journal.pone.0059030, Bochkarev2014Universals-vers, Morales2018} and the American Physical Society (APS) literature. In the APS literature, for example, such analysis has shown how research trends emerge due to the Matthew effect~\cite{perc2013self}. However, vast territory remains to be explored with new statistical methods.

Building on these insights, we hypothesize that in scientific corpora, the universal distinction between stable and fluctuating components of language
acquires a structural meaning: while the common vocabulary forms a shared
scientific language, the more specialized and dynamic terms encode the
differentiation between subfields. Our study applies statistical linguistic methods to a large set of physics
articles from the APS. We move beyond simple word
counts to build linguistic profiles of different subfields. We study both
static distributions, as described by Zipf’s law, and temporal dynamics using
rank diversity, a recent metric introduced to measure the stability of
vocabulary over time~\cite{Cocho2015, Morales2016, Sanchez2018, e26090734}.

Our analysis reveals that while the APS journals share a common scientific language, distinct clusters appear that correspond to closely related subfields. We find that specialized journals tend to reuse the same set of terms, showing a more stable core vocabulary. Although general journals show more diversity, reflecting their wider scope, their core vocabulary is less stable than that of the specialized journals with a more thematic focus. When we compare vocabularies directly, the differences between fields become clearer.

We also extend our analysis from the language of physics to the physicists themselves. The language of the field is built on the work of historical figures such as Coulomb, Fermi, and Boltzmann. We study how often these scientists are mentioned in the literature and compare their presence in specialized journals to their broader cultural fame, using the Pantheon dataset based on Wikipedia~\cite{pantheon,Yu2016}. The results highlight the gap between cultural fame and ongoing scientific relevance, showing that each subfield maintains its own intellectual history and hierarchy of figures.

More broadly, this study demonstrates that analyzing scientific language can reveal the structure and dynamics of science. By treating the physics literature as a linguistic dataset, we uncover the unique fingerprints of its subfields, marked by stable vocabularies, different rates of linguistic change, and specific sets of historical references. The strength of these patterns allowed us to build a classifier that can predict the home journal of an article based only on word frequencies. This result confirms our central idea: the language of a field is a powerful indicator of its identity. This work provides a new map of physics drawn not from citations but from words and concepts, offering a framework to study how disciplines evolve and how scientific communities preserve their culture through shared language.

The article is structured as follows. We first describe the datasets used for
our comparative analysis in \sref{sec:data}. The results, \sref{sec:results},
are then presented in five parts. We begin by examining word frequency
distributions and their temporal variations using rank diversity. Next, we
measure the similarity between journals and other text corpora, such as books
and social media. Following this, we identify content words that are unique to
a specific journal or common across several publications. We then detail the
development and performance of an article classifier designed to assign
publications to their respective journals based on specialized vocabulary. The
results section concludes with an analysis of how frequently prominent
physicists are mentioned, comparing their academic visibility with their
broader cultural recognition. Finally, we summarize our key findings and
discuss their implications in \sref{sec:conclusions}.
\section{Data} \label{sec:data}\begin{table} \centering
    \small
    \begin{tabular}{|c|c|c|}
    \hline
    Journal & Abbreviation & Scope \\
    \hline
     Phys. Rev. A.  & PRA & Atomic, molecular, \\ & &  optical physics and \\ & & quantum information \\
     \hline Phys. Rev. B.   & PRB & Condensed matter and \\ & & material physics \\
    \hline Phys. Rev. C. & PRC & Nuclear physics \\
    \hline Phys. Rev. D. & PRD & Particles, fields, \\ & & gravitation and cosmology \\
    \hline Phys. Rev. E. & PRE & Statistical, non-linear, \\ & & biological and soft \\ & & matter physics \\ 
    \hline Phys. Rev. X. & PRX &  Broad subject \\ & & coverage encouraging \\ & & communication across \\ & & related fields \\ 
    \hline Phys. Rev. Lett. & PRL &  Fundamental research \\ & & on all topics \\ & & related to all \\ & & fields of physics \\ 
    \hline Rev. Mod. Phys. & RMP &  The full range \\ & & of applied, fundamental, \\ & & and interdisciplinary \\ & & physics research topics \\
    \hline
    \end{tabular}
    \caption{Summary of the eight journals selected for this study from the American Physical Society (APS).}
    \label{table:summary_APS}
\end{table} 

This section outlines the data sources, the collection process, and the preprocessing steps taken prior to the analysis. The dataset used in this study consists of words extracted from articles in the APS historical archive. As APS journals dictate American English for publication, the analyzed corpus consists entirely of American English texts. The specific journals included in our analysis, along with their abbreviations and scopes, are listed in Table~\ref{table:summary_APS}. A statistical summary of the dataset, detailing the number of articles, total words, and unique content words obtained for each journal, is presented in Table~\ref{table:dataset}.

Data was obtained using the APS Harvesting API, with access granted by the
APS Publisher’s Office in collaboration with the chief information officer. The original articles were retrieved in PDF format, from which plain text was extracted using the standard open-source utility pdftotext (Poppler). Since text in PDFs is stored as a sequence of drawing instructions in the content stream, text extraction required careful handling to ensure
correct character encoding and ordering. However, the extracted text was not
always perfectly accurate and required further cleaning and processing.
To refine the dataset, tokenization was performed using a custom Python script that split the text by whitespace while filtering out punctuation marks. This custom approach was chosen over standard tokenizers to ensure precise control over token boundaries in physics texts, which are populated with specialized notation. Following tokenization, a filtering step was applied to remove nonexistent words, such as \textit{ergies}, \textit{DePartnzent}, and \textit{vrvrvv}, which are noise that results from PDF-to-text extraction errors. 

Additionally, grammatical function words were filtered out to keep only content words. Function words carry little lexical meaning and primarily serve structural functions (e.g., prepositions, pronouns, auxiliary verbs, conjunctions, and articles). 
In contrast, content words such as nouns, verbs, adjectives, and adverbs convey substantive meaning. In computational linguistics, function words are typically removed using predefined \textit{stop-word} lists. We removed them using Google's Stop-Words project~\cite{StopWords}. In addition, operators, numbers, and words that contain numerical values were excluded. 
In Table~\ref{table:dataset}, we present the names of the journals, the time period, the total number of articles used per journal, the number of unique content word types (abbreviated as content types), the total number of word types, and the total number of word tokens obtained from the dataset. For clarity, content types represent the unique words that carry semantic meaning (such as nouns, verbs, and adjectives) after excluding grammatical function words; word types indicate the total number of unique words (the full vocabulary); and word tokens refer to the count of all word occurrences, including repetitions.

\begin{table} \centering
    \resizebox{\columnwidth}{!}{\begin{tabular}{|l|c|c|c|c|c|}
    \hline
        \textbf{\scriptsize Journal} &  \textbf{\scriptsize Years} & \textbf{\scriptsize Articles} 
            & \textbf{\scriptsize Content } & \textbf{\scriptsize Word} & \textbf{\scriptsize Word} \\
            & & & \textbf{\scriptsize Types} &  \textbf{\scriptsize Types} & \textbf{\scriptsize Tokens} \\
        \hline \hline
         PRA & 1970-2017 & 75,814 & 704,706 & 7,785,727 & 442,529,270\\ \hline
         PRB & 1970-2017 & 181,448 & 1,369,539 & 14,219,044 & 1,042,627,003 \\ \hline
         PRC & 1970-2017 & 38,438 & 416,954 & 4,033,079 & 232,047,600 \\ \hline
         PRD & 1970-2017 & 84,200 & 715,481 & 10,234,971 & 635,540,043 \\ \hline
         PRE & 1993-2017 & 55,352 & 508,521 & 4,835,352 & 361,730,682 \\ \hline
         PRL & 1973-2017 & 112,813 & 798,264 & 5,309,306 & 347,405,415 \\ \hline
         PRX & 2012-2017 & 1,048 & 83,808 & 302,042 & 10,352,078 \\ \hline
         RMP & 1970-2017 & 1,508 & 267,453 & 1,270,671 & 48,650,390 \\ \hline
    \end{tabular}
    }
    \caption{Information on the dataset collected for this research. Columns show the name of the journals, the time period, the total number of articles used per journal, the number of unique content word types, the total number of word types, and the total volume of word tokens.}
    \label{table:dataset}
\end{table}

For comparison purposes, two additional datasets from previous studies were
incorporated. The first dataset comprises words from English books recorded in
the Google Ngrams dataset between 1800 and 2008~\cite{Michel14012011},
specifically considering the highest-ranked words in the latest available
year (2008). The second dataset consists of words from geolocated tweets in New
York City collected between January and October, 2014~\cite{urbano2015,
e26090734}. 

To further analyze word patterns, we constructed $N$-gram blocks ($N = 1,\dots,6$). A $1$-gram (monogram, also called unigram) represents a single word; a
$2$-gram (bigram) consists of two consecutive words, and so on. 
These $N$-grams were constructed without function words. For example, the sentence ``quantum phase transition'' 
yields two $2$-grams: (``quantum phase'' and ``phase transition'').

It is worth noting that although enforcing a single English variant (American English) reduces spelling variability in lower-ranked words, the stability of the core vocabulary mainly consists of function words and specialized physics terminology, reflecting the structured nature of scientific language.

The entire project was implemented using the Python programming language.
Executable files, datasets, visualizations, and all relevant materials
necessary to reproduce the results are available upon request from the authors.

\section{Methods and results} \label{sec:results} \subsection{Frequency and rank diversity} \label{sec:frequency}

Our statistical analysis begins with an examination of word frequency and temporal variations in word usage. To analyze the first, we test the dataset for Zipf's law. This step is not just for verification; we will later use the properties of Zipf's law to develop and test the formulas for our methods. For the latter, we quantify the changes over time using diversity.
\par
To ensure comparability in the calculation of word frequency and rank diversity between
journals, we employed length normalization. The dataset was standardized to contain the same number of word tokens
within a fixed year range while preserving the original word distribution for
each journal. A new dataset was constructed covering the years 2012–2017 (to ensure a sensible comparison with PRX, which started publishing in 2012).

Word selection followed the roulette wheel selection method (which is equivalent to statistical bootstrapping, random sampling with replacement), which maintains the same word distribution across journals. This method assigns a fitness value $f_{i}$, defined as the absolute frequency (total count) of the word in the original corpus, to each word $i$ within the journal dataset. The probability of selecting the word $i$ is given by
\[ p_{i} = \frac{f_{i}}{\Sigma_{j=1}^{n}f_{j}} \]
where $n$ represents the total number of words in the dataset. Since the probability of selection is proportional to fitness, the word distribution in the selected
subset mirrors the original distribution of the dataset. 
\par
Zipf observed a universal tendency in large corpora where words ranked by
frequency follow a power law of the form $f \propto 1/k$, where $k$ represents the
rank of the word and $f$ denotes its relative frequency~\cite{newman2005power,
clauset2009power}. Higher-ranked words appear more frequently, while
lower-ranked words are rarer. This pattern, now known as Zipf’s law, extends
beyond linguistics to various social and physical phenomena. However, Zipf’s
law provides only a rough approximation of precise statistics in rank-frequency
distributions in languages. 

\begin{figure}
    \centering
    \includegraphics[width=\linewidth]{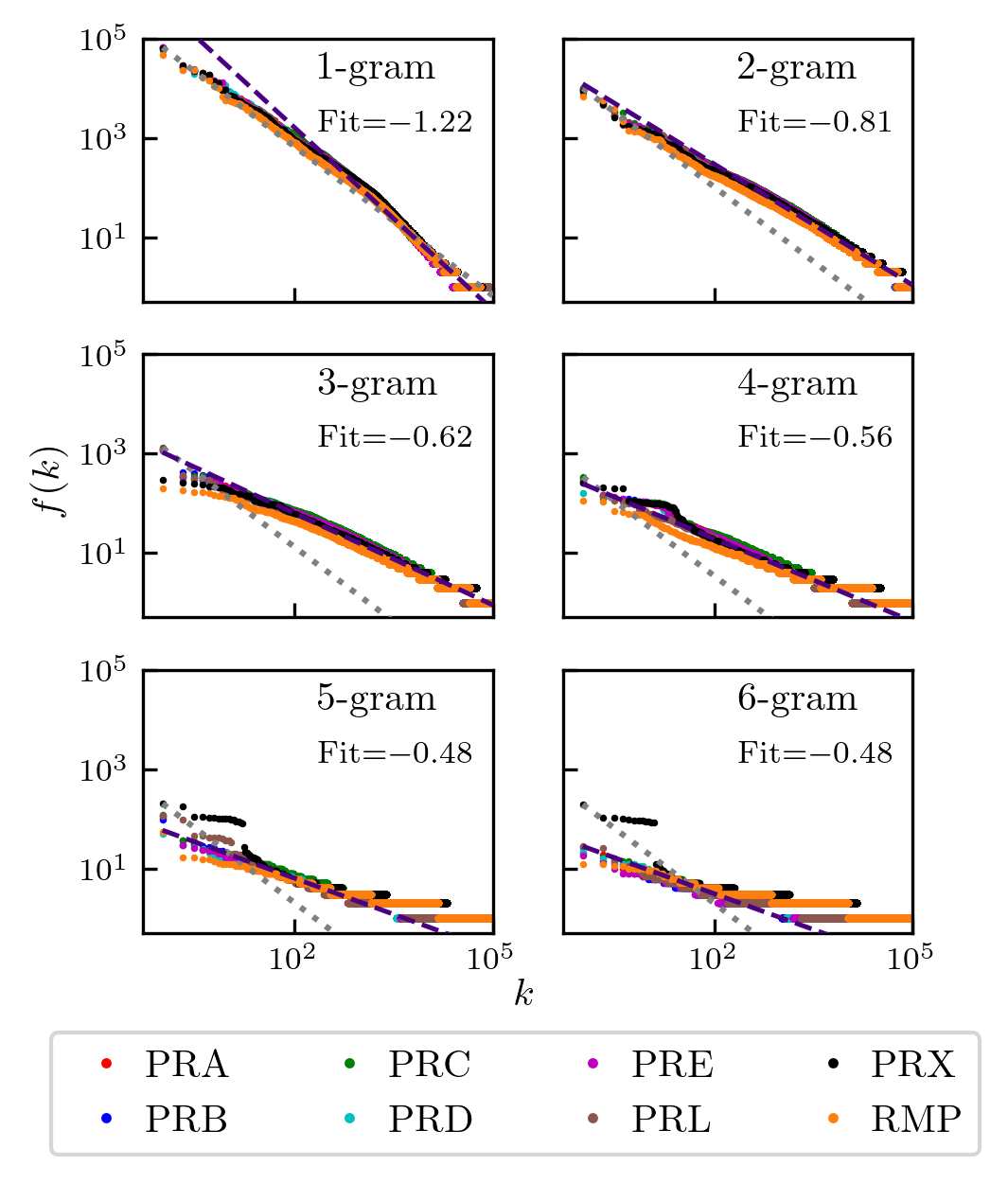}
    \caption{
    Word frequency per journal for $N$-grams with $N=1$ to $6$. The observed frequency distributions follow a power law for all considered cases. The dashed line represents the best linear fit calculated for the scaling region ($f(k) \ge 5$), and the value of the exponent is presented in each plot. The dotted gray line represents the exact Zipfian reference slope of $-1$. Deviations for 5-grams and 6-grams sequences in the PRX dataset are discussed in the main text. The data is normalized to ensure a similar number of data points per journal.}
    \label{fig:freq}
\end{figure}

Figure~\ref{fig:freq} shows the frequency distribution of $N$-grams in journal articles from $N=1$ to $6$. As expected, single words ($1$-grams) occur more frequently, with their distribution exhibiting a near-linear decline on a log-log scale, consistent with a slope of approximately $-1$, in agreement with classical Zipf's law. 
The $1$-gram distribution (Figure~\ref{fig:freq}, top left) suggests a two-regime structure, a highly frequent core vocabulary followed by a tail of specialized words, which is characteristic of complex linguistic systems~\cite{Petersen2012, Gerlach2013}.
As $N$ increases, the absolute frequency of $N$-grams naturally decreases, as longer sequences of words are less likely to occur. In particular, a plateau emerges for $N=4, 5,$ and $6$, reflecting the prevalence of standardized phrases commonly used in publications, such as those published by the APS. 
As illustrated by the linear fits (dashed lines) calculated for the scaling regions ($f(k) \ge 5$), higher-order $N$-grams ($N \ge 2$) exhibit rank-frequency distributions with different power-law exponents compared to the theoretical Zipfian reference of $-1$ (dotted gray lines). This deviation is a known statistical property of complex sequences. Mathematically proved by Egghe~\cite{Egghe2000} and empirically observed across large corpora by Ha et al.~\cite{Ha2003} and Williams et al.~\cite{Williams2015}, Zipfian decay with an exponent of $-1$ does not hold for sets of higher-order $N$-grams, which follow modified power-law distributions.

Another interesting detail is the large relative number of common $6$-grams observed for PRX. This is due to new phrases added to publications, such as {\it published by the American Physical Society}. This phrase was added around 2014, but since PRX has been published since 2011, the relative
frequency of the phrase has changed.

We aim to quantify how the usage of words—or more generally, $N$-grams—evolves
over time. {\it Rank diversity}, denoted as $d(k)$, measures the variability of words
occupying a specific rank $k$ over a series of time
intervals~\cite{Morales2018, Cocho2015}. It is defined as the ratio
between the number of distinct words observed in rank $k$ in all time intervals and the total number of time intervals. A maximum rank diversity of $d(k) = 1$
occurs when a completely different word appears at rank $k$ in each time step,
indicating maximal variability. In contrast, lower values of $d(k)$ suggest that
the same word or a limited set of words consistently occupies that rank. Thus,
rank diversity serves as a measure of the temporal dynamism of $N$-grams,
providing insight into the stability or fluidity of word rankings within a
dataset. Remarkably, universal behavior has been observed in a wide range
of systems: in open systems, rank diversity tends to follow a displaced and
rescaled error function, hereafter referred to as a sigmoid, which provides an
excellent fit to empirical data in various domains~\cite{Cocho2015,
Morales2021, Iniguez2022}. This characteristic has even emerged from extremely
simple models~\cite{Iniguez2022}.

More precisely, the sigmoid function $\Phi_{\mu,\sigma}$ is the cumulative distribution function of
a Gaussian, expressed as a function of $\log_{10} k$:
\begin{equation}
\Phi_{\mu,\sigma}(\log_{10} k)=\frac{1}{\sigma\sqrt{2\pi}}
    \int_{-\infty}^{\log_{10} k} e^{-\frac{(y-\mu)^2}{2\sigma^2}}\,\mathrm{d}y.
\label{eq:sigmoid}
\end{equation}
The mean $\mu$ locates the inflection point where $d(k)\approx 1/2$, while
the standard deviation $\sigma$ sets the scale over which $d(k)$ transitions
between its extremal values: for $\log_{10} k \gg \mu+\sigma$, $\Phi_{\mu,\sigma}$
approaches one exponentially fast, and for $\log_{10} k \ll \mu-\sigma$ it
approaches zero. The parameters $\mu$ and $\sigma$ are obtained by least-squares
fitting of \eref{eq:sigmoid} to the empirical rank diversity of each dataset.

\begin{figure} \centering    \includegraphics{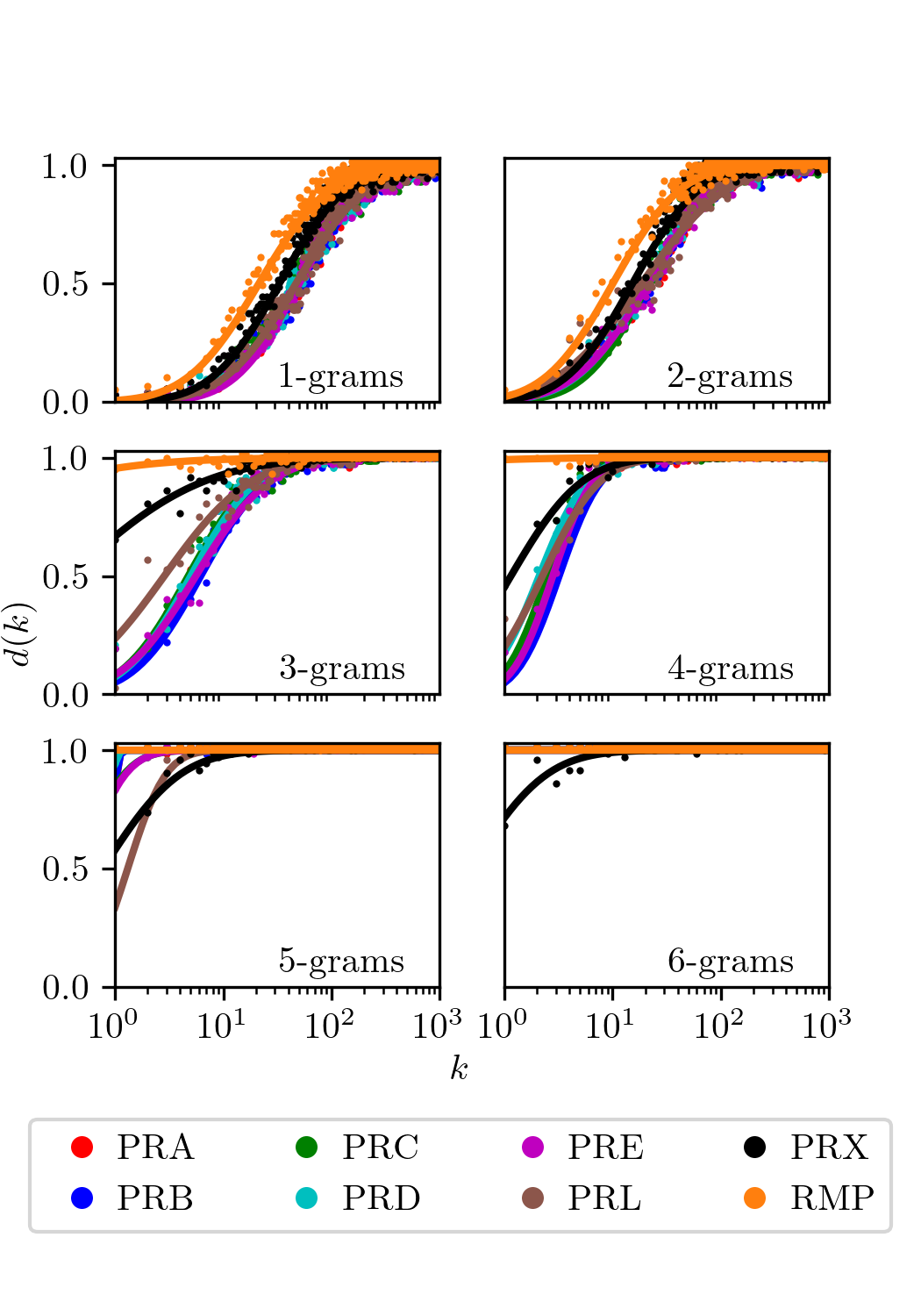}
\caption{
    Rank diversity $d(k)$ for $N$-grams with $N=1$ to $N=6$ in a time interval $\Delta t=1$ of one month. The solid lines represent the best fits to the sigmoid function $\Phi_{\mu,\sigma}$ defined in Eq.~(\ref{eq:sigmoid}). The x-axis displays the rank $k$ on a logarithmic scale, and the fits are calculated as a function of $\log_{10} k$. The curves exhibit a sigmoid shape, which is a universal behavior found in other complex systems~\cite{Iniguez2022}. As the number of grams increases, the curves degenerate due to the rapid growth in rank diversity. The sigmoid shifts to lower ranks for general journals, reflecting their linguistic variability. The data for each journal was length normalized to contain the same number of content tokens (the total occurrences of words after removing the function words).
    }
     \label{fig:rank1}
\end{figure}

The results for a one-month time step are presented in \fref{fig:rank1};
similar patterns hold for other time steps. We show rank diversity for all journals and all $N$-grams considered in this study. We also include fits
to \eref{eq:sigmoid}, where the center $\mu$ and
width $\sigma$ of the corresponding Gaussian serve as fitting parameters
(see~\cite{Cocho2015} for methodological details). To ensure a fair comparison,
we restricted the analysis to data collected between 2011, when PRX
was first published, and 2017. 

Analysis of the rank diversity curves in Figure~\ref{fig:rank1} reveals
several key findings. First, the empirical data are closely aligned with the
sigmoid functions fitted across all datasets, confirming the robustness of the
ansatz proposed in~\cite{Cocho2015} and observed in a wide variety of systems~\cite{Iniguez2022}.
As anticipated, we observed low diversity at the top ranks, indicating
the consistent dominance of a small set of high-frequency words. For $1$-grams,
higher ranks show increased diversity, reflecting greater lexical
variation. Specialized corpora, exemplified by domain-specific journals,
consistently exhibit lower $1$-gram diversity, suggesting a more stable and
restricted vocabulary. In contrast, corpora from general journals display
higher $1$-gram diversity, consistent with their broader topical scope and greater linguistic
variability. For higher-order $N$-grams ($2$- to $6$-grams), rank diversity
captures changes in phrase usage. Higher $d(k)$ values at these levels suggest
significant changes in multiword expressions over time. In particular, journals
with similar thematic content often show similar diversity patterns for both
$1$-grams and higher-order $N$-grams, implying shared discourse structures or
terminology.

\subsection{Similarity} 

We analyze and compare the frequency-based ranking of words in different
journals to identify linguistic affinities and divergences. Furthermore, we
include a comparative analysis with $N$-gram corpora derived from published
books~\cite{Morales2018} and Twitter/X~\cite{e26090734} to
distinguish the lexical characteristics of scientific literature from those of
other language domains.

We consider the Rank-Biased Overlap
(RBO) distance~\cite{rbo}, which quantifies the similarity between the ranked
lists. This measure was preferred over others as it maximized the differences
between journals. RBO is defined as:
\begin{equation}
\label{eq:rbo}
	RBO(A,B,p,k_\text{max}) = (1-p)\sum_{k=1}^{k_\text{max}} p^{k-1} \frac{ |A_{1:k} \cap B_{1:k}|} {k}.
\end{equation}
where $A$ and $B$ are the lists being compared, $k_\text{max}$ represents the
ranking depth, and $|A_{1:k} \cap B_{1:k}|$ is the number of common elements between $A$ and $B$ up to depth $k$.
The term $\frac{|A_{1:k} \cap B_{1:k}|}{k}$ denotes the
proportion of agreement between $A$ and $B$. The parameter $p$, ranging from 0 to 1 excluding both endpoints $p=0$ and $p=1$, controls the emphasis on the top-ranked elements; for values closer to 1, the weights $p^{k-1}$ last longer and {\it vice versa}. An RBO value of 0
indicates that both rankings, in fact, have no elements in common (up to
$k_\text{max}$). We set $p = 0.98$, for which the equation $p^k =1/e$ gives
$k\approx 50$, and it is expected that the measure converges to the same range scale.
A further refinement proved useful: distinguishing content words from function words. 

\begin{figure} \centering
\includegraphics[width=\linewidth]{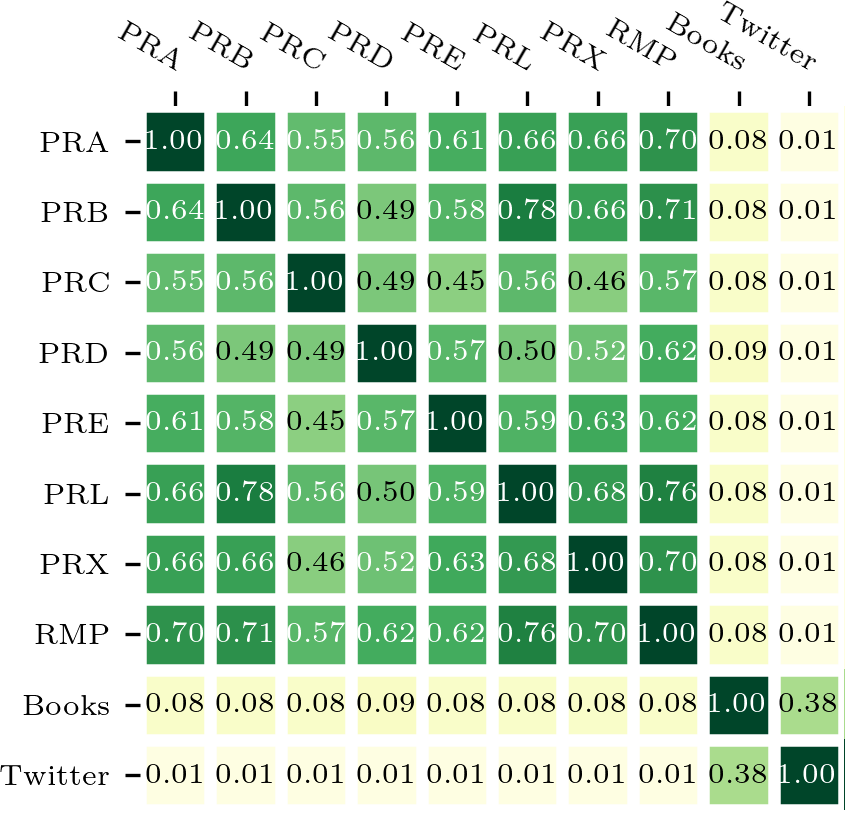}
\includegraphics[width=\linewidth]{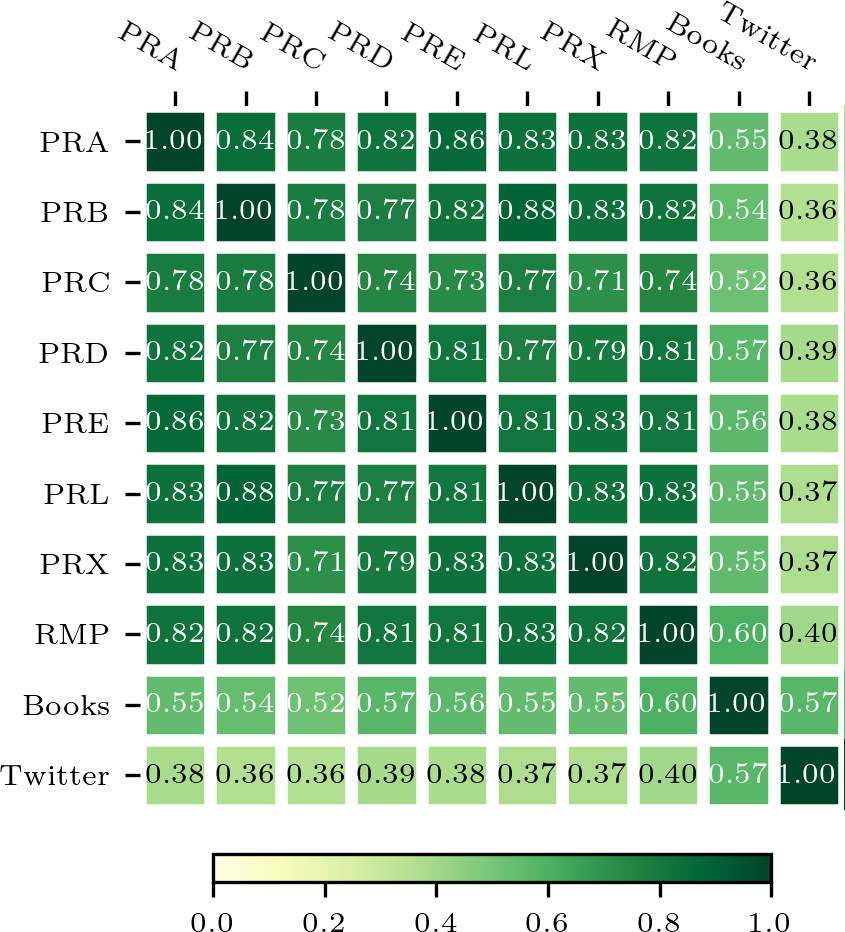}
	\caption{(a) RBO distance between the top 200 content words. (b) RBO distance between the top 200 words from the complete dataset. The RBO similarity values are visibly higher in (b) because the complete dataset includes common function words that are shared by all journals. Plot (a), which filters these function words out, reveals the lower similarity based only on specialized terminology. Since these function words are common to all journals, their inclusion increases the total percentage of shared words, which in turn results in higher RBO similarity scores.}
\label{fig:overlaps}
\end{figure} When we consider only content words, which communicate the primary meaning of a
text, the similarity results are notably different from those based on the
complete vocabulary. The function words are highly frequent and often dominate
lower ranks, thereby significantly influencing overall similarity measures. As
shown in \fref{fig:overlaps}, a restricted analysis of content words is
crucial because function words can obscure more meaningful comparisons between
datasets. In this context, PRL shows the highest similarity with PRB and RMP.
In contrast, PRC exhibits the least similarity with PRE and PRX. This suggests
that in academic publishing, the degree of shared core vocabulary depends on
the specific thematic focus.
We also tried similarity comparisons using PRX and RMP journals, finding the
same trend in the results.

Our findings indicate an important difference between types of text.
The Twitter/X dataset is the most different, showing a large dissimilarity to academic journals and an even greater dissimilarity to books. In contrast, books and academic journals share a moderate amount of vocabulary. By far, the highest similarity is found among the different APS journals themselves, regardless of their specialized subfields.
This suggests a basic consistency in
scientific language that goes beyond specific disciplines. However, once
function words are included in the analysis, the overall similarity across all
datasets, including journals, books, and Twitter/X, increases considerably. This
is expected, as function words form a universal grammatical backbone across
diverse forms of written communication. Despite this increasing similarity with
the inclusion of function words, the distinct patterns of lexical usage remain evident,
especially the strong dissimilarity of Twitter/X due to its informal language,
slang, and the use of emojis, hashtags, and user name mentions.

\begin{figure} \centering
    \includegraphics[width=\linewidth]
    {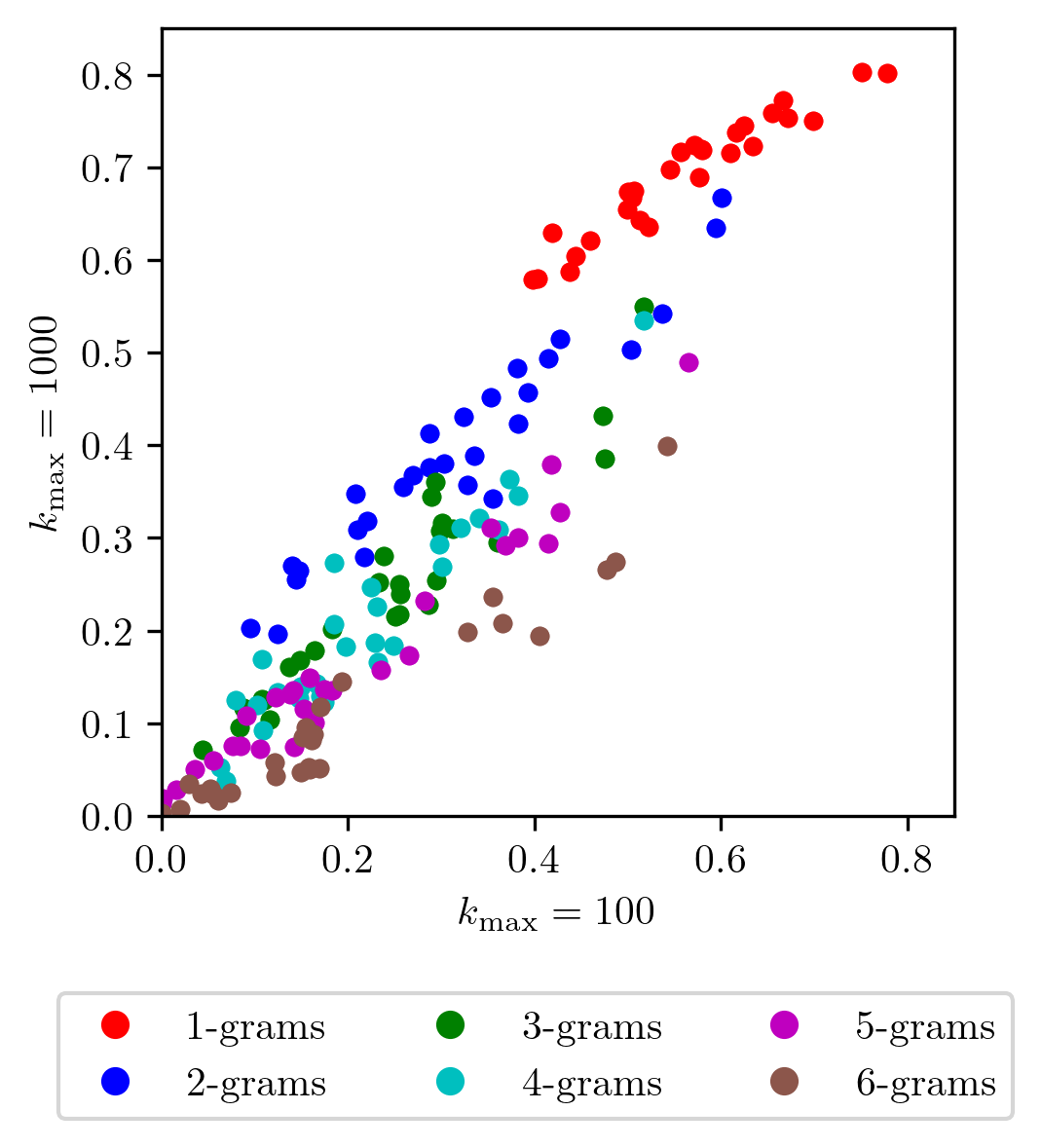}
	\caption{This scatter plot evaluates the stability of the similarity measure by comparing the RBO similarity for journal pairs calculated using their top 100 content words (x-axis) versus their top 1000 content words (y-axis). A single point represents one journal pair.
A linear trend emerges,
indicating that journals with given similarity in their most frequent 100
content words also exhibit a similar similarity when considering their top 1000
content words. Notably, all similarity values for $1$-grams (single words) exceed
$0.5$. This high baseline similarity for individual words suggests a consistent
core vocabulary across these academic publications, even as the depth of
analysis increases.
}
\label{fig:dispersion}
\end{figure} Figure~\ref{fig:dispersion} presents a scatter plot that compares similarities
at different ranking depths ($k_\text{max}=100$ vs. $k_\text{max}=1000$). Each point represents the
similarity between pairs of journals, with colors indicating different $N$-gram
groups. 
Our analysis reveals that the number of words used does not significantly alter
the findings related to ranking depth. For $1$-gram, all similarity values
consistently exceed $0.5$, indicating stability and reliability in the ranking
data. This high similarity suggests a consistent core vocabulary and robust
ranking across different depths, implying that the relative order of individual
words remains largely preserved. Conversely, a low similarity would suggest
 unstable or random word rankings. 
This would imply that the journals share no meaningful core vocabulary and that their top-ranked words are noise rather than a reflection of a stable, shared thematic focus.
This observed consistency in $1$-gram
rankings provides a strong foundation for further analysis. As the value of $N$ increases, we observe a corresponding decrease in the similarity
of ranks, suggesting that while individual word usage is relatively stable, the
usage of multiword expressions becomes more dynamic and less consistent across
different contexts.

\begin{figure} \centering
    \includegraphics{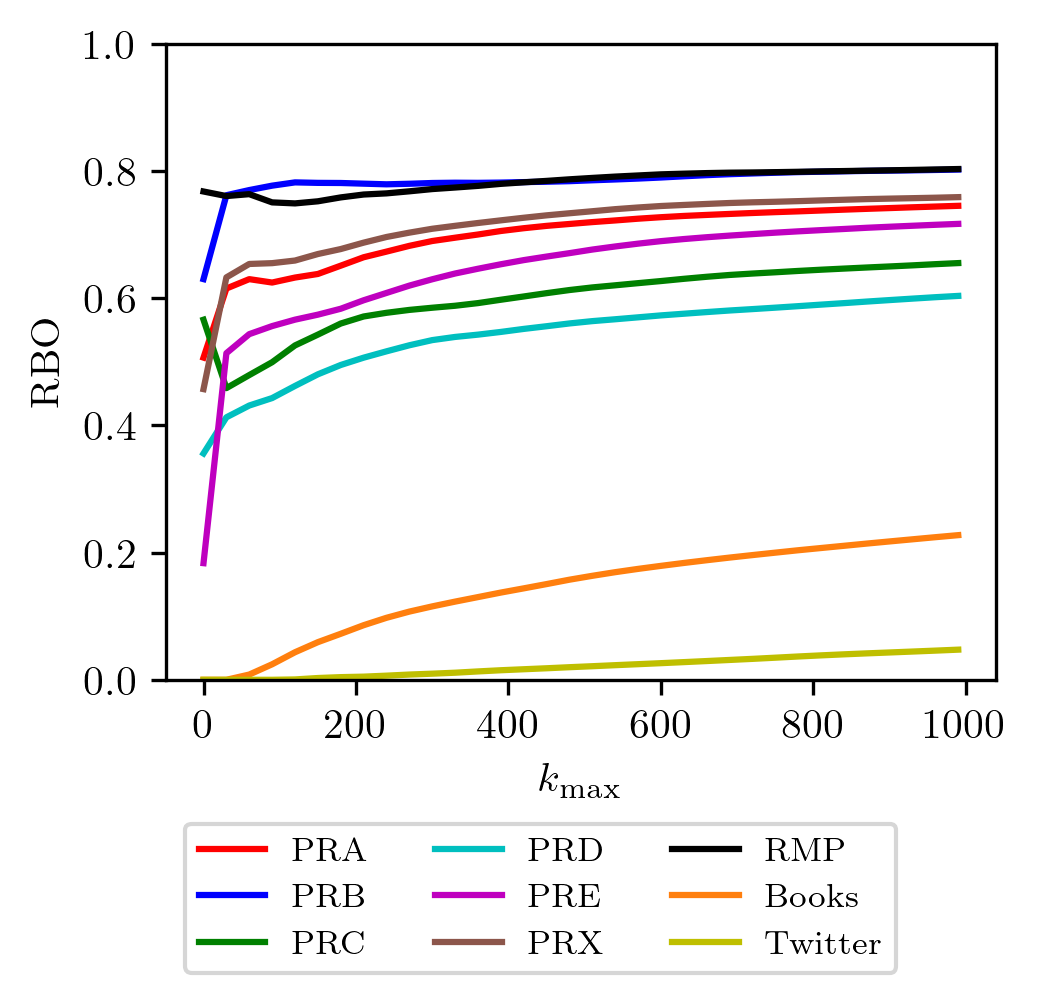}
    \caption{The figure shows how RBO similarity for PRL changes as we consider an increasing number of top-ranked words ($k_\text{max}$). As $k_\text{max}$ increases, the RBO similarity stabilizes, indicating that the initial highly-ranked items mainly define the core similarity between the journals. 
     The words at the top 100 of the ranked lists are what mostly define their similarity. The items farther down the list have less influence on the overall similarity score. 
}
\label{fig:evolution}
\end{figure}

Figure~\ref{fig:evolution} shows the change in similarity as the word count increases for PRL compared to other APS journals, Twitter/X, and English-language books. We observe that similarity values stabilize at distinct levels: the values for other APS journals are relatively high, stabilizing between approximately 0.5 and 0.8, while the similarity with books is much lower, stabilizing around 0.25, and the similarity with Twitter/X is near zero.
This
stabilization is consistent with the fundamental differences in language use
between these distinct corpora. Academic journals, such as those published by the
APS, are intended for specialized audiences and employ precise field-specific
terminology. Books, while often descriptive, maintain a more formal linguistic
style. In contrast, Twitter/X prioritizes brevity and expressiveness, leading to
the use of informal language and unique structural conventions. The point at
which similarity stabilizes, alongside the maximum value of $k$ ($k_\text{max}$)
considered in the ranking depth, is important to understand the extent of
lexical overlap. Our findings suggest that similar stabilization patterns and
the influence of $k_\text{max}$ might be observed in other comparative analyzes
involving diverse text corpora.

These findings highlight that the distinct linguistic characteristics of different
textual sources, such as books, academic articles, or social media, tend to use different vocabulary, grammar patterns, and word frequencies.
Each type of text reflects its own linguistic fingerprint; for example, academic texts can favor formal structures and specialized vocabulary, while social media posts might use more casual language~\cite{heylighen2002variation}.

\subsection{Unique and common content words} 

In this section, we identify both common words shared among different
journals and distinctive words unique to each one. This analysis provides
insight into key concepts used to communicate physics while also highlighting
specialized terminology characteristic of individual journals.

\begin{table}[t] \newcommand{\commonword}{\bf}
\newcommand{\uniqueword}{\it}
\centering
\begin{adjustbox}{width=0.45\textwidth}
\begin{tabular}{|l|l|l|l|l|l|}
\hline
\bf Rank & \bf PRA & \bf PRB & \bf PRC & \bf PRD & \bf PRE \\
\hline
\hline 1 & state & \commonword energy & \commonword energy & \uniqueword mass & model \\
\hline 2 & states & \uniqueword temperature & \uniqueword mev & \commonword energy & system \\
\hline 3 & \commonword energy & state & data & model & \commonword function \\
\hline 4 & \uniqueword quantum & \uniqueword magnetic & state & field & case \\
\hline 5 & field & field & states & case & \commonword results \\
\hline 6 & \commonword function & states & model & order & \commonword energy \\
\hline 7 & case & \commonword results & \uniqueword cross & \commonword function & phase \\
\hline 8 & system & \commonword function & \commonword results & \uniqueword theory & number \\
\hline 9 & \commonword results & model & \uniqueword nuclear & \uniqueword terms & different \\
\hline 10 & number & phase & \commonword values & \commonword results & \commonword values \\
\hline 11 & phase & \uniqueword surface & \uniqueword energies & data & equation \\
\hline 12 & \uniqueword wave & \uniqueword structure & \commonword function & \uniqueword form & order \\
\hline 13 & \commonword values & \uniqueword spin & \uniqueword calculations & \uniqueword gauge & value \\
\hline 14 & \uniqueword laser & shown & \uniqueword experimental & \uniqueword gev & density \\
\hline 15 & \uniqueword electron & case & \uniqueword nuclei & value & shown \\
\hline 16 & potential & different & potential & \commonword values & \uniqueword distribution \\
\hline 17 & shown & order & \uniqueword obtained & equation & field \\
\hline 18 & different & system & \uniqueword reaction & \uniqueword large & state \\
\hline 19 & \uniqueword atoms & \commonword values & \uniqueword scattering & same & same \\
\hline 20 & density & density & \uniqueword neutron & \uniqueword term & \uniqueword dynamics \\
\hline \end{tabular}
   \end{adjustbox}
\caption{Top-20 content words from the specialized journals. Words in bold are
common across all five journals, while italicized words are unique to a single
journal within this list. These two sets of words allows us to identify important
concepts in all fields of physics (such as \textit{energy}) and concepts
characteristic of each individual journal (such as \textit{quantum}).}
\label{table:common}
\end{table} 

Table~\ref{table:common} displays the 20 most common words in the five specialized journals. Within this top-20 list, words that are unique to a single journal are in italics, while words common to all five journals are in bold.
Notably, {\it energy}, a fundamental concept in physics, appears as a common
term. Other frequently occurring words in journals include {\it functions}, {\it results},
and {\it values}, all of which play a crucial role in conveying scientific findings.
In contrast, words unique to each journal reflect their specific research
focus. For instance, in PRA, distinctive terms include {\it quantum}, {\it
wave}, {\it laser}, {\it electron}, and {\it atoms}, all of which align with
topics commonly discussed in that journal.

\begin{table*} \begin{tabular}
{|c|c||c|c||c|c||c|c||c|c|}
\hline
\multicolumn{2}{|c|}{PRA} & 
\multicolumn{2}{|c|}{PRB} & 
\multicolumn{2}{|c|}{PRC} & 
\multicolumn{2}{|c|}{PRD} & 
\multicolumn{2}{|c|}{PRE} \\ 
 \hline \hline 
state & 1-3 & temperature & 2-23 & mev & 2-131 & mass & 1-24 & model & 1-3 \\ \hline 
states & 2-5 & magnetic & 4-122 & data & 3-11 & order & 6-12 & system & 2-8 \\ \hline 
quantum & 4-45 & surface & 11-32 & cross & 7-27 & theory & 8-33 & function & 3-6 \\ \hline 
wave & 12-43 & structure & 12-52 & nuclear & 9-410 & terms & 9-32 & results & 5-7 \\ \hline 
laser & 14-296 & spin & 13-56 & energies & 11-72 & form & 12-34 & phase & 7-10 \\ \hline 
electron & 15-23 & transition & 22-30 & calculations & 13-46 & gauge & 13-952 & number & 8-10 \\ \hline 
atoms & 19-40 & band & 26-82 & due & 27-39 & gev & 14-103 & different & 9-16 \\ \hline 
atomic & 29-152 & observed & 28-40 & nuclei & 15-1526 & large & 18-27 & equation & 11-17 \\ \hline 
frequency & 30-81 & lattice & 30-76 & obtained & 17-22 & term & 20-70 & value & 13-15 \\ \hline 
matrix & 35-54 & dependence & 32-70 & reaction & 18-577 & limit & 21-50 & density & 14-20 \\ \hline 
pulse & 45-385 & sample & 34-312 & scattering & 19-35 & decay & 22-28 & distribution & 16-42 \\ \hline 
corresponding & 46-56 & effect & 42-65 & neutron & 20-639 & quark & 23-201 & dynamics & 20-106 \\ \hline 
beam & 47-73 & found & 44-59 & kev & 21-677 & scalar & 26-649 & small & 21-33 \\ \hline 
atom & 49-161 & shows & 51-61 & interaction & 25-28 & equations & 27-37 & particles & 24-81 \\ \hline 
approximation & 51-100 & show & 53-57 & momentum & 26-44 & parameters & 28-39 & systems & 25-63 \\ \hline 
optical & 55-136 & along & 54-118 & calculated & 27-39 & scale & 29-121 & behavior & 26-49 \\ \hline 
set & 56-79 & spectra & 55-72 & present & 28-38 & fields & 32-140 & point & 28-52 \\ \hline 
method & 57-63 & properties & 56-96 & angular & 35-153 & space & 36-93 & velocity & 29-158 \\ \hline 
hamiltonian & 59-116 & electrons & 58-120 & level & 36-102 & functions & 37-40 & parameter & 33-38 \\ \hline 
ionization & 62-1424 & transition & 22-30 & excitation & 37-90 & models & 40-97 & particle & 35-66 \\ \hline 
\end{tabular}
\caption{
Compilation of unique words identified for each specialized journal and their corresponding rank intervals. For each word, the range indicates its rank within the given journal ($r_w^i$) followed by its highest rank in any of the other journals ($r_w^{\bar{i}}$). The width of this interval quantifies the distinction of a word and serves to define the specialization factor defined in Eq.~(\ref{eq:swi}), an important building block of Eq.~(\ref{eq:IF}), and which is a core component of the article classifier. 
}
\label{tab:unique}
\end{table*} 

The uniqueness of a word is measured by its lifetime ranking. That is, the range of ranks that starts from its highest position in one journal down to the rank at which it first appears in a second journal. For example, the term \textit{system} first appears in PRE at rank 2, and its lifetime (the range where it remains unique) extends to rank 8, when it also appears in PRA. The list of unique words, along with their corresponding lifetime ranking, is compiled in Table~\ref{tab:unique}. The duration of this range serves as an indicator of its characteristic relevance to a journal. For example, \textit{laser} (PRA), \textit{magnetic} (PRB), \textit{nuclear} (PRC), \textit{gauge} (PRD), and \textit{dynamics} (PRE) all exhibit long rank ranges, reinforcing their strong association with each respective journal. In contrast, words with a short range, such as \textit{transition} in PRB or \textit{model} in PRE, may represent statistical fluctuations rather than distinctive terminology.

\begin{table} \begin{tabular}{|c|c|c|}
\hline
Word & Common Rank & English Rank \\
\hline
\hline
energy	& 6  & 457	\\ \hline
results	& 10 & 361	\\ \hline
function	& 12 & 519	\\ \hline
values	& 19 & 579	\\ \hline
model		& 24 & 317	\\ \hline
value 	& 24 & 221	\\ \hline
state 	& 31 & 62	\\ \hline
same 		& 32 & 45	\\ \hline
different 	& 34 & 84	\\ \hline
obtained 	& 34 & $>1000$	\\ \hline
shown 	& 35 & 430	\\ \hline
number 	& 36 & 95	\\ \hline
case 		& 38 & 83	\\ \hline
potential 	& 38 & 729	\\ \hline
density 	& 41 & $>1000$	\\ \hline
data 		& 43 & 184	\\ \hline
large 	& 48 & 142	\\ \hline
parameters 	& 52 & $>1000$	\\ \hline
order 	& 55 & 108	\\ \hline
terms 	& 64 & 369	\\ \hline
\end{tabular}
\caption{Table of common words. The range of when they became common in the scientific journals, and their range in general English. It shows both key physics concepts such as ``energy'' and less significant words such as ``same,'' reflecting the journals' thematic scope and linguistic characteristics.}
\label{tab:commondetodas}
\end{table} 

Examining common words across journals also provides valuable information. In
Table~\ref{table:common}, energy becomes common in rank 6, highlighting its
fundamental role in the physics discourse. Table~\ref{tab:commondetodas}
presents a list of common words, the rank at which they become common, and
their corresponding rank in English-language books~\cite{Michel14012011}. 
This
comparison reveals that many essential physics concepts (e.g., {\it energy}) and
mathematical terms used in physics (e.g., {\it function}) are distinctive across
journals. Furthermore, words such as {\it same}, while not necessarily central to
physics, exhibit similar ranking patterns to those found in general English
usage.

\subsection{Article classifier} \label{sec:classifier}
In this section, we introduce an article classifier that relies on word rankings, demonstrating the predictive power of specialized vocabulary. The primary objective of this algorithm is to show that statistical linguistics, specifically Zipfian distributions and rank differences, can provide enough information to differentiate between closely related physics subdisciplines. The algorithm separates the vocabulary with the highest predictive power by defining two key metrics: the specialization of a word in a given journal and its importance factor in a specific article. Next, we detail the formulation and performance of this classification pipeline.

To identify distinctive words for each journal, we introduce the specialization factor $S_w^i$, where $w$ is a given word and $i$ is the journal in which $w$ is most frequent (i.e., has the lowest rank number). It is defined as the ratio of the word's rank in the next-most-frequent journal, $r_w^{\bar{i}}$, to its rank in journal $i$, $r_w^i$:
\begin{equation}
S_w^i = \frac{r_w^{\bar{i}} }{r_w^i};
\label{eq:swi}
\end{equation}
since $r_w^i \le r_w^{\bar{i}}$ by construction, we have $S_w^i \ge 1$. Under Zipf's law, this ratio directly reflects the relative frequency of the word across journals: a large $S_w^i$ indicates that the word is substantially more common in journal $i$ than elsewhere. Each word is thus assigned to the journal where it appears most frequently. For example, as shown in Table~\ref{table:common}, the word \textit{states} has a rank of 2 in PRA and a rank of 5 in PRC, giving $S_{\text{states}}^{\text{PRA}} = 5/2 = 2.5$.
The specialization factor also depends on the cutoff $K$, the maximum number of top-ranked words considered. If a word does not appear in the top $K$ words of another journal, its rank there is set to $K+1$. For example, the word \textit{magnetic} has a rank of 4 in PRB and a rank of 121 in PRA. For $K=100$, \textit{magnetic} falls outside PRA's list, so $r_{\text{magnetic}}^{\bar{i}} = 101$, giving $S_{\text{magnetic}}^{\text{PRB}} = 25.25$. For $K=1000$, the actual rank of 121 is used, giving $S_{\text{magnetic}}^{\text{PRB}} = 30.25$. As $K$ increases, more terms emerge as distinctive for each journal. However, choosing $K$ too large is counterproductive: words at high ranks occur rarely, so their counts are statistically noisy, and their ranking is unreliable. Furthermore, at large ranks, both $r_w^i$ and $r_w^{\bar{i}}$ become comparable in magnitude, driving $S_w^i = r_w^{\bar{i}}/r_w^i$ toward 1 and making the distinction between journals negligible. There is therefore an optimal range for $K$, which we explore in \sref{sec:classifier}. \par

To classify an article $t$, we assess the significance of each word within it relative to the journal where the word holds the highest rank. Because word frequencies follow Zipf’s law ($f_w \propto 1/r_w$), logarithmic rank is the natural linear scale for these distributions: equal steps in $\log_{10} r$ correspond to equal multiplicative steps in frequency. Therefore, a raw rank difference of $\Delta r = 1$ carries a very different meaning at rank~2 than at rank~100. The importance factor is therefore defined by linear interpolation in $\log_{10}$-rank space:
\begin{equation}
I_w^t = \frac {\log_{10} \left(r_w^{\bar i} / r_w^t \right) } {\log_{10} (S_w^i)}
= \frac{\log_{10} ( r_w^t ) - \log_{10} (r_w^{\bar i} )} {\log_{10}  (r_w^i)  - \log_{10} (r_w^{\bar i}) }.
\label{eq:IF}
\end{equation}
This places the article’s word rank within the interval $[r_w^i,\, r_w^{\bar{i}}]$ on a logarithmic scale, so that the interpolation is uniform in frequency space.
The factor equals $1$ when $r_w^t = r_w^i$, meaning the word appears in the article exactly as often as in journal~$i$, where it ranks highest.
It equals $0$ when $r_w^t = r_w^{\bar{i}}$, matching the next-closest journal, and becomes negative when the word is used even less frequently than in $\bar{i}$.

\begin{figure} \centering
    \includegraphics[scale=0.7]{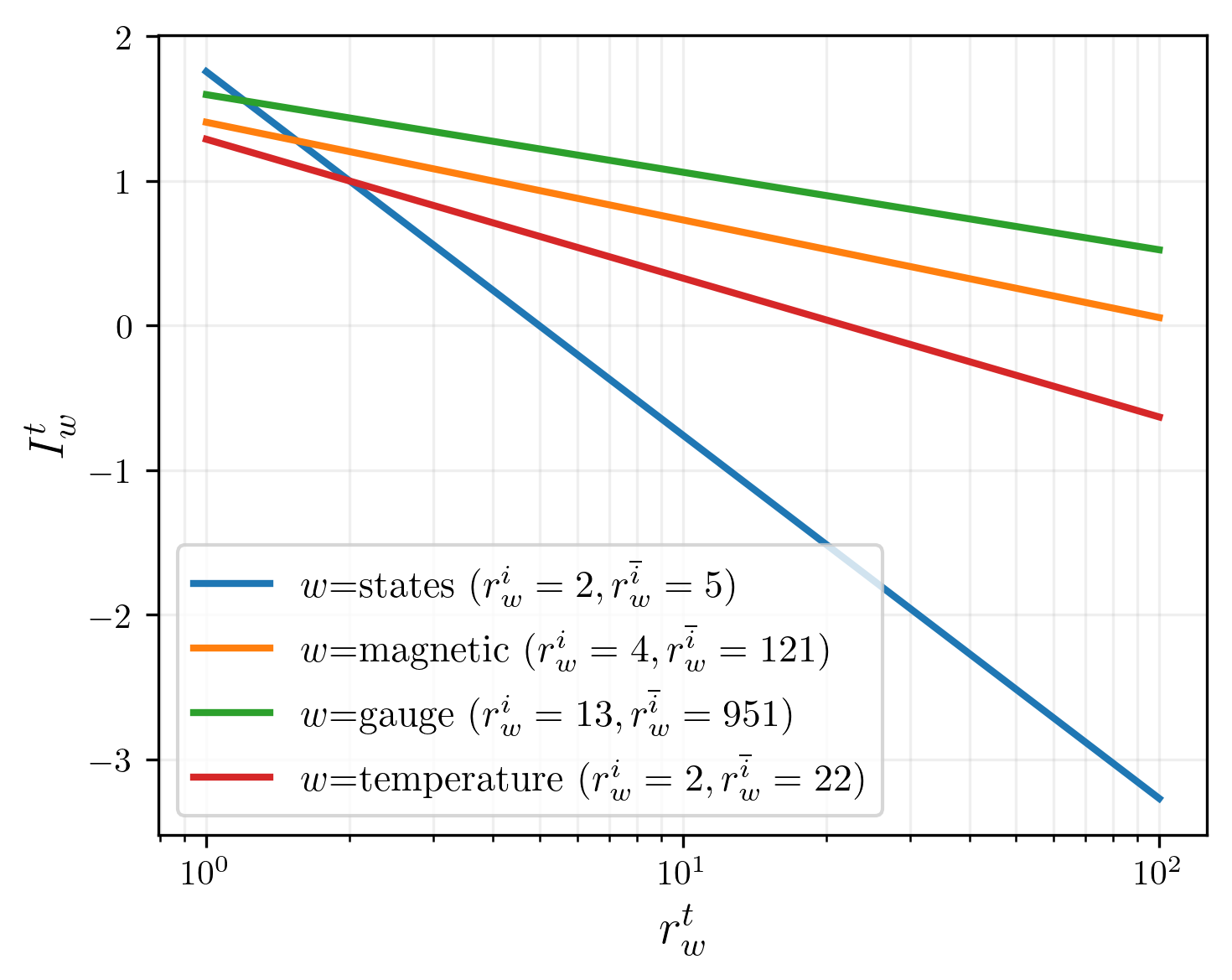}
    \caption{
    The importance factor, \eref{eq:IF}, as a function of a word's rank in an article, plotted for different words with different specialization levels. The words, with data taken from Table~\ref{tab:unique}, are \textit{states}, \textit{temperature}, \textit{magnetic}, and \textit{gauge}.  The plot demonstrates that the classification power of a word is determined by this specialization lifetime.}
    \label{fig:importance_factor}
\end{figure}

For example, the word \textit{temperature} appears in PRB at rank 2 and next at rank 22. If an article contains temperature at rank 1, the importance factor is approximately $I_{\text{temperature}}^t \approx 1.29$. 
However, if the same word appears in rank 400, its importance factor is considerably lower and negative ($r_{\text{temperature}}^t=400$, $I_{\text{temperature}}^t \approx -1.21$). Figure~\ref{fig:importance_factor} summarizes this behavior by plotting the importance factor $I_w^t$ as a continuous function of the article rank $r_w^t$ for four different instances of $w$. 

The classification algorithm can be described using three main steps:
\begin{enumerate}
    \item \textbf{Training (Vocabulary Extraction):} Using the 80\% training set, we calculate the specialization factor $S_w^i$ for all words across all journals using Eq.~(\ref{eq:swi}). We filter this global vocabulary by discarding any word where $S_w^i \le S_0$. This leaves each journal with a dictionary of highly indicative terms.
    \item \textbf{Scoring the Target Article:} For an unseen target article $t$, we first compute the internal rank $r_w^t$ of all its words. Then, for each journal $j$, we calculate a total score $C_j$. To do this, we cross-reference the words in article $t$ with the specialized dictionary of journal $j$. For every matched word, we compute its importance factor $I_w^t$ using Eq.~(\ref{eq:IF}) and sum them up: $C_j = \sum_{w} I_w^t$.
    \item \textbf{Decision:} The article $t$ is classified into the journal that achieves the maximum score: $\text{Prediction} = \text{argmax}_j (C_j)$.
\end{enumerate}

As an example, suppose we set the threshold to $S_0 = 5$, and we want to classify a new article $t$. We observe that the article contains the words ``magnetic'' and ``gauge''. From our training data (Table~\ref{tab:unique}), ``magnetic'' is a PRB-specialized word with $S_{\text{magnetic}}^{\text{PRB}} \approx 30.25$ ($r^{\text{PRB}}=4, r^{\overline{\text{PRB}} }=121$), while ``gauge'' is a PRD-specialized word with $S_{\text{gauge}}^{\text{PRD}} \approx 73.15$ ($r^{\text{PRD}}=13, r^{\overline{\text{PRD}} }=951$). Upon analyzing article $t$, we find that ``magnetic'' is heavily used, ranking very high at $r_{\text{magnetic}}^t = 10$, whereas ``gauge'' is barely mentioned, ranking poorly at $r_{\text{gauge}}^t = 500$. We compute their importance factors for their respective journals. For PRB: $I_{\text{magnetic}}^t = \frac{\log_{10}(121/10)}{\log_{10}(30.25)} \approx 0.73$. For PRD: $I_{gauge}^t = \frac{\log_{10}(951/500)}{\log_{10}(73.15)} \approx 0.15$. Assuming these are the only specialized words present, the total score for PRB is $C_{\text{PRB}} = 0.73$ and for PRD is $C_{\text{PRD}} = 0.15$. The algorithm correctly classifies the article into PRB.

\begin{figure} \centering
\begin{tikzpicture}
\node at (0,0) {\includegraphics[scale=0.32]{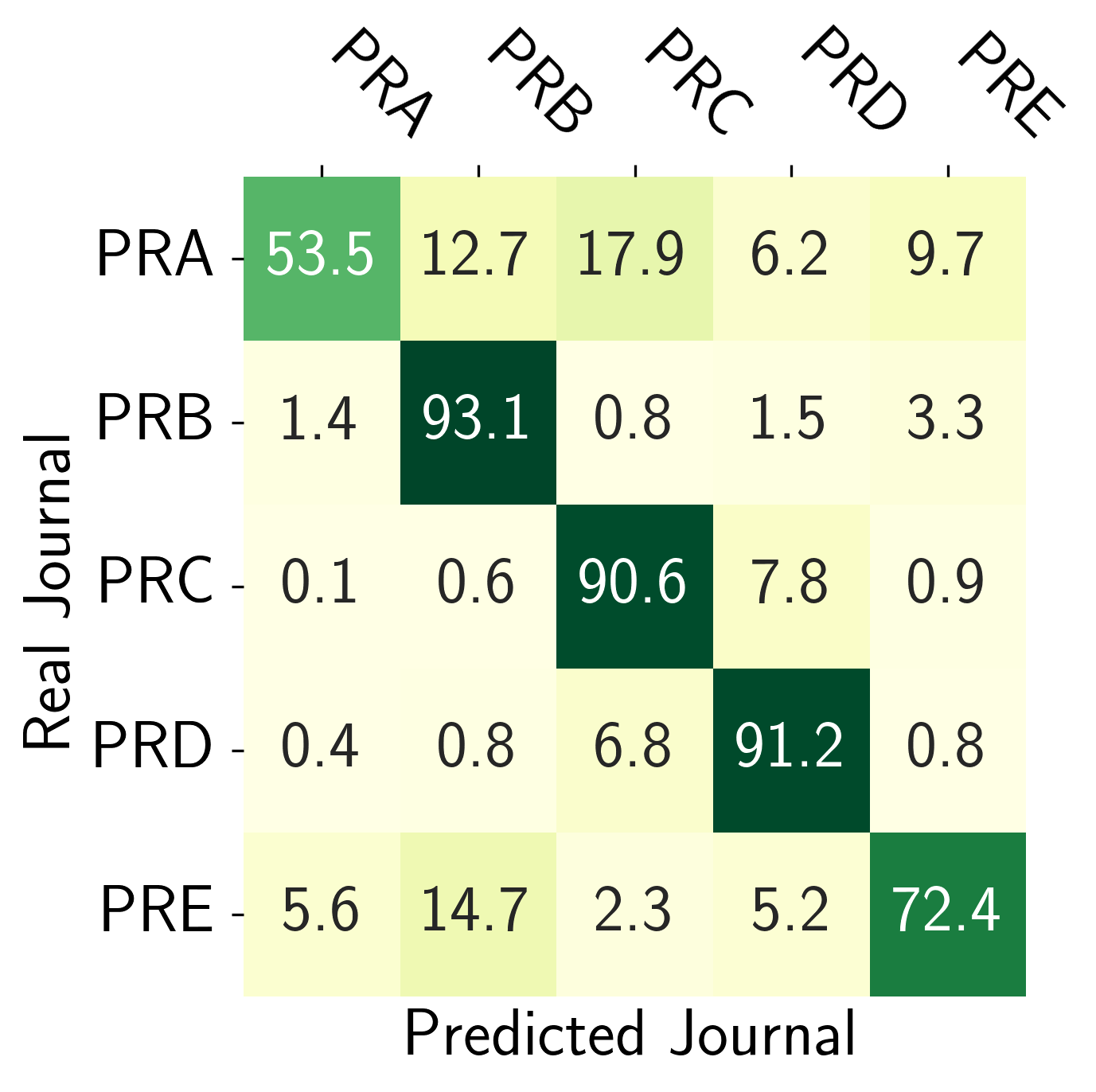}};
\node at (0,4.0) {\includegraphics[scale=0.32]{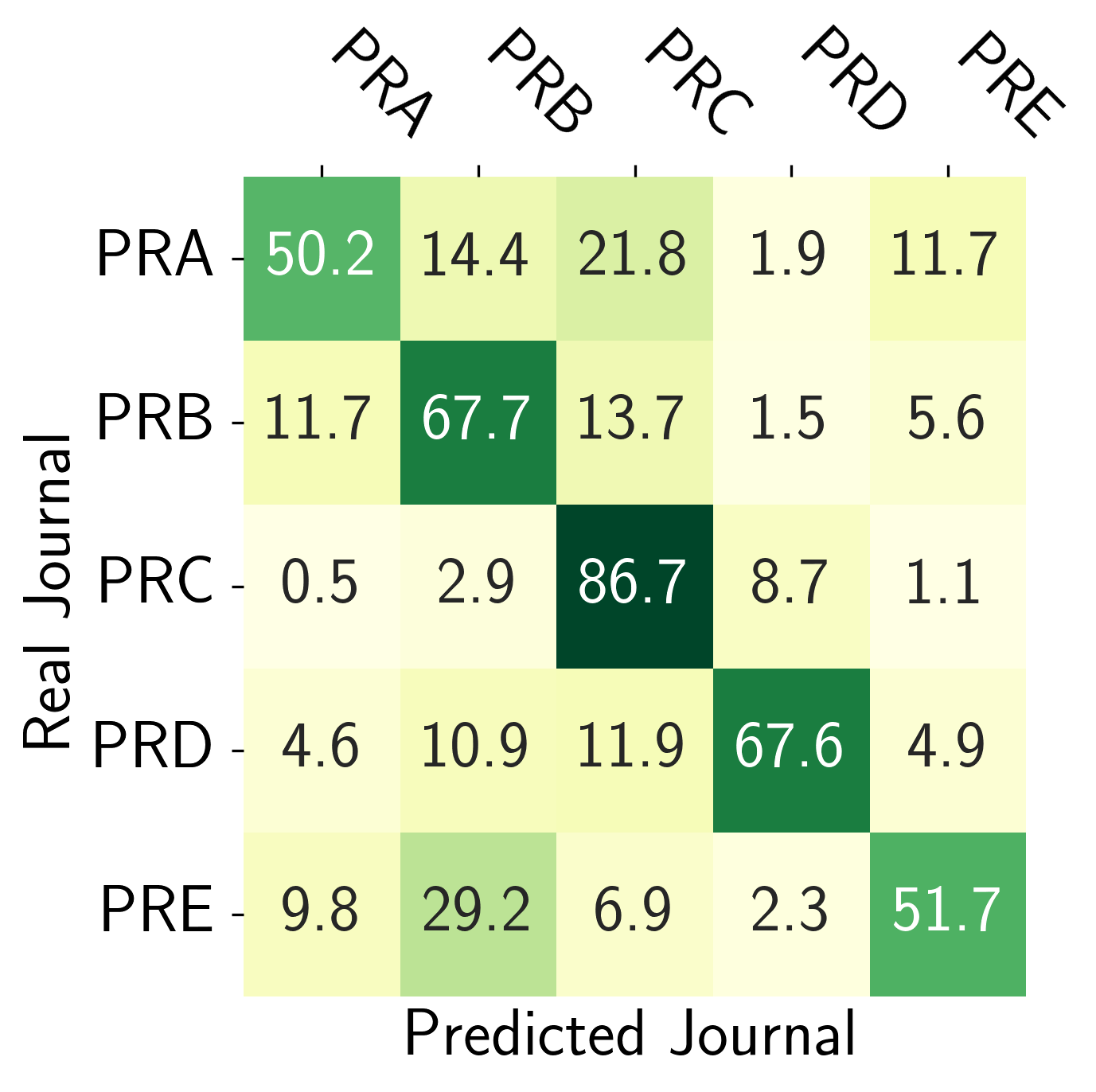}};
\node at (4.2,4.0) {\includegraphics[scale=0.32]{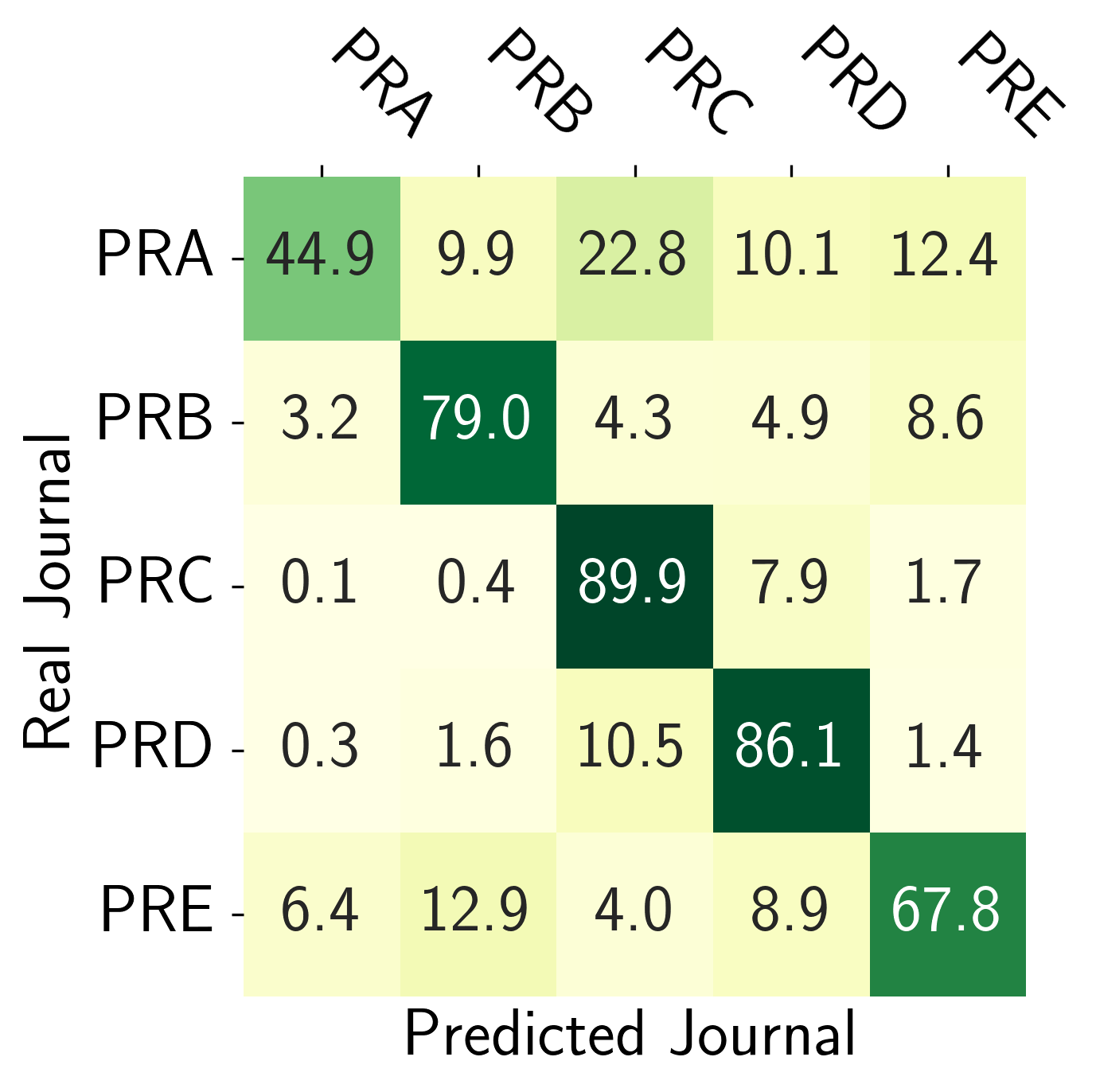}};
\node at (4.3, -0.3) {\includegraphics[scale=0.5]{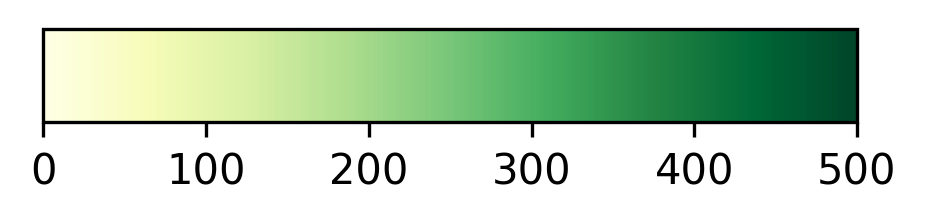}};
\node at (-1.7,1.6) {\footnotesize (c)};
\node at (-1.7,5.5) {\footnotesize (a)};
\node at (2.5,5.5) {\footnotesize (b)};
\end{tikzpicture}
\caption{
Confusion matrices showing the percentage of correctly classified and misclassified articles evaluated on the 20\% test set, using a specialization factor threshold of $S_0 = 5$. Numbers within the cells represent classification percentages. The analysis is shown for values of $K =$ (a) 100, (b) 1000, and (c) 10 000. Accuracy improves as the vocabulary size $K$ increases, with $K = 10\,000$ evaluating the highest classification performance across most journals.}
\label{fig:predictions}
\end{figure}

Figure~\ref{fig:predictions} presents the classification results, where the rows indicate the true journals and the columns show the predicted classifications. 
The data was partitioned using an 80-20 split: 80\% of the articles constituted the training set used to establish each specialized vocabulary of the journals and compute the specialization factors, while the remaining 20\% served as the unseen test set to measure classification accuracy.
The confusion matrices for a threshold specialization factor of $S_0=5$ across different rank lengths $K$ show how vocabulary size impacts classification accuracy, evaluated on the 20\% test set. For example, using $K=100$ words, 14.4\% of the articles from PRA were misclassified as belonging to PRB; increasing to $K=1000$ reduces errors for most journals, such as PRB (improving from 67.7\% to 79.0\%) and PRE (from 51.7\% to 67.8\%), although PRA drops in accuracy at this intermediate length. Furthermore, increasing the vocabulary to $K=10\,000$ words evaluates the highest classification performance across all journals, capturing specialized vocabulary to differentiate the texts. At this size, PRB, PRC, and PRD achieve accuracy rates above 90\% (93.1\%, 90.6\%, and 91.2\%, respectively).

\begin{figure} \centering
      \includegraphics
    {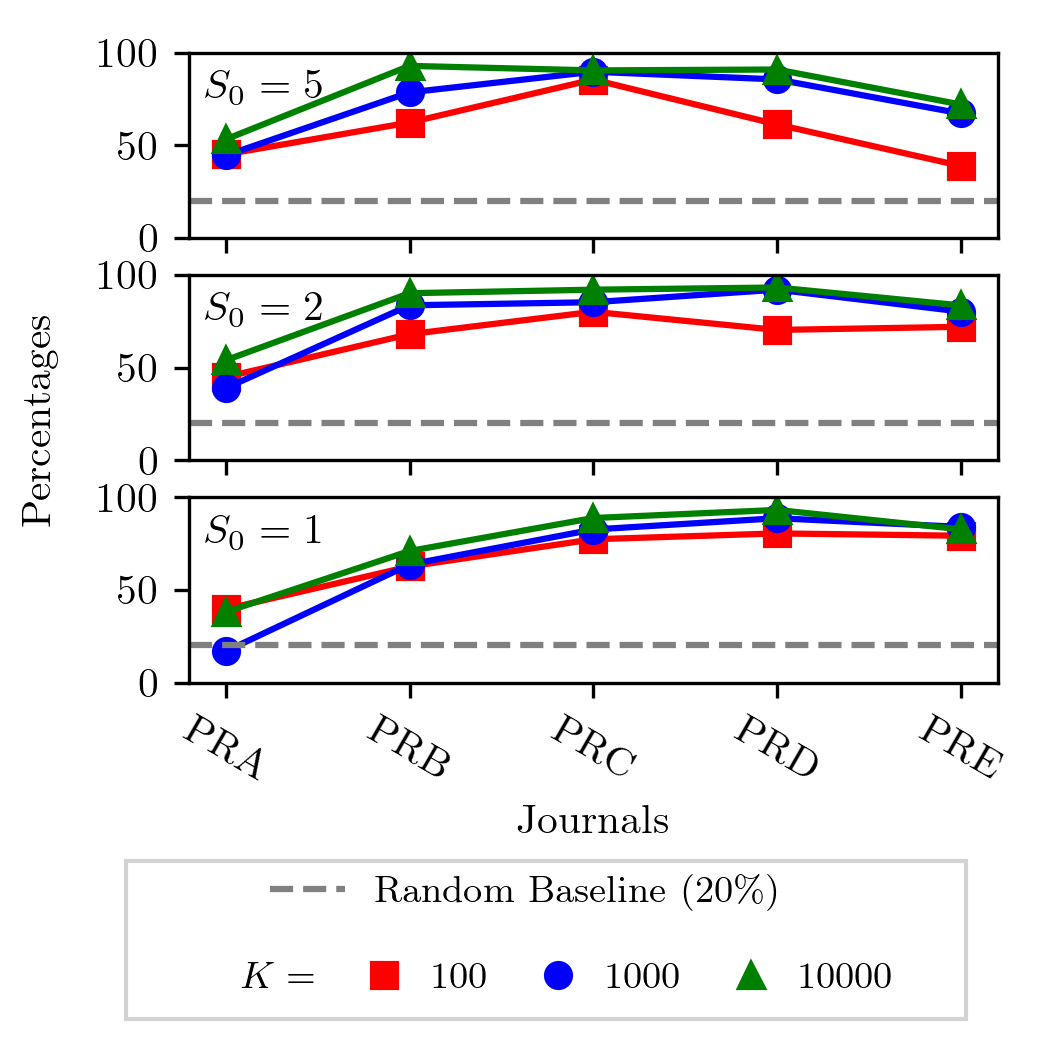}
    \caption{Classification accuracy of APS articles based on the percentage of correctly classified texts from the 20\% test set. Results are shown for different values of $K$ (100, 1000, and 10 000) and specialization factor thresholds $S_0$ (5, 2, and 1) for the top-ranked words. The dashed horizontal line indicates the 20\% accuracy baseline expected from a random classifier. Increasing the specialization factor improves the accuracy of the classifier.}
    \label{fig:rate}
\end{figure}

Figure~\ref{fig:rate} presents the percentage of articles correctly classified from the test set for each journal, exploring different specialization factor thresholds ($S_0 = 1, 2, 5$) and vocabulary sizes ($K$). A specialization factor threshold of $S_0=5$ evaluates the best results. We included a dashed horizontal line representing a random classifier baseline, which corresponds to an accuracy of 20\% (since there are five possible journals). The margin between our results and this baseline demonstrates the predictive power of the method. Although the intrinsic lexical overlaps among the journals prevent perfect classification, setting $K=10\,000$ at $S_0=5$ maximizes the capability of the model to identify the correct journal.

 \subsection{Physicists mentions} 

To examine the distinction of scientists in the academic literature, we analyzed
the most frequently mentioned physicists in the scientific journals included in this study, comparing
their presence across specialized and general physics publications. We aim to
understand how the visibility of these figures varies across different fields
and how this relates to their broader recognition. 

To investigate the presence and influence of important physicists in academic communication, our study used a list of 200 influential physicists. This list was compiled from the Pantheon project~\cite{pantheon,Yu2016}, a resource that uses Wikipedia data to quantify the attention historical figures receive in different language editions. We chose the Pantheon list because it provides a robust measure of a physicist's general cultural impact and recognition beyond purely academic citations, offering a broader perspective on their public visibility.
Using this list, we analyzed the frequency of physicist surnames within the Physical Review journals. It is important to note that our analysis is based solely on surname mentions. This approach introduces some ambiguity, as a surname can refer to the physicist themselves, their associated concepts (e.g., Faraday's law rather than Michael Faraday, or the Coulomb unit of electric charge rather than Charles-Augustin de Coulomb), or appear as a bibliographic reference (e.g., ``Anderson''). Furthermore, some names, such as ``Curie,'' are ambiguous and could refer to either Marie or Pierre Curie, which our method does not differentiate.

Tables~\ref{table:famous} and~\ref{table:famous_per_journal} show the ranks of physicists based on the frequency of mentions within the APS journals. Table~\ref{table:famous} tracks the 10 most recognized physicists according to Pantheon and lists their rank within each of the eight journals. Table~\ref{table:famous_per_journal}, on the other hand, identifies the top 10 physicists most frequently mentioned for each of the eight journals individually, showing which historical figures are the most prominent within each specific area. These rankings reflect the frequency with which a physicist's name appears in the content of a given journal, rather than their overall scientific importance or impact. These tables show that the importance of a physicist, as indicated
by mention frequency, varies significantly across different subfields. For
example, Röntgen, a Nobel laureate famous for his work on x-rays, does not have a high frequency in PRA, which focuses on atomic, molecular, and
optical physics. This discrepancy shows that even highly celebrated figures
might not be frequently cited by name in every domain, especially if their
foundational work has become so fundamental that their direct attribution is
less common than the use of concepts or units derived from their work. Comparing the rankings across these tables reveals which physicists are most frequently mentioned by name within specific areas of physics. This comparison highlights the specialized lexical relevance of historical figures for current research in different areas. For instance, a physicist who ranks highly in PRC (nuclear physics) but low in other journals demonstrates a concentrated influence, indicating that they are a subject of ongoing discussion primarily within the nuclear physics community.

We observed a significant divergence, confirmed by a low correlation, between the rankings derived from journal mentions and those from the Pantheon project, which measures broader cultural recognition. This disparity highlights the difference between broad cultural impact and specific scientific citation practices. Pantheon captures the social and historical impact of a physicist, while journal mentions reflect direct contributions within specialized research domains. For example, Isaac Newton, ranked first in Pantheon for his widespread cultural impact, is rarely mentioned by name in the journals, as his contributions are embedded in laws or units (like ``N''). Similarly, the legacy of a physicist is often invoked through derived units, such as MegaElectron Volts (MeV) in PRC (Table~\ref{table:common}). This pattern suggests that the scientific legacy of a physicist, encapsulated in concepts, laws, or units, is more deeply integrated into the discourse than their direct personal mention, demonstrating that the criteria for ``prominence'' vary significantly between general cultural and specialized scientific contexts.

To further refine our analysis, we specifically looked at the context in which
certain surnames appeared in the articles. This allowed us to distinguish
between mentions of a physicist's contributions or their direct person, and
instances where their name simply appeared in a bibliographic reference. Table~\ref{table:famous_per_journal} illustrates this challenge, as the high frequency of common surnames listed there, such as Chen and Lee, makes it difficult to determine if they are being mentioned for their contributions or if they are simply appearing in bibliographic references.
Surnames such as Chen, Lee, and Anderson frequently appear in reference lists. Without
analyzing the surrounding text, it is difficult to determine if these are
citations to a specific individual's work or common surnames of different
authors in the bibliography. This contextual analysis is important for
accurately assessing the distinction of physicists based on direct discussion
rather than incidental referencing.

\begin{figure} \centering
\includegraphics[width=\linewidth]{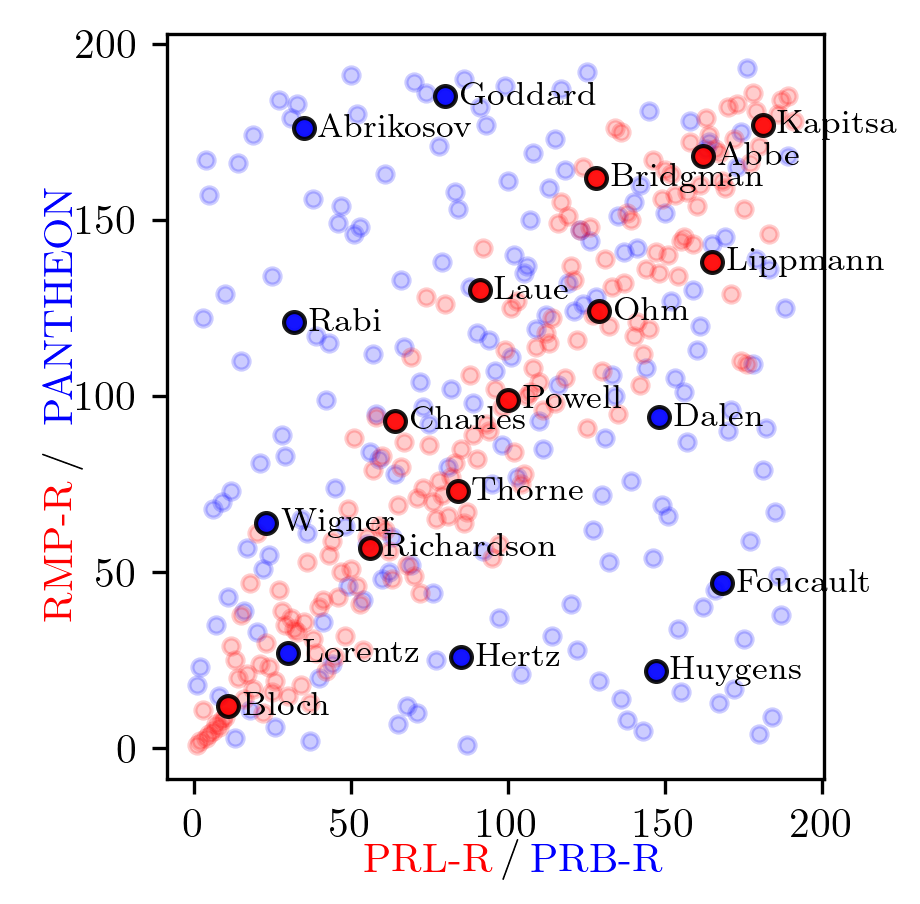}
\caption{Relation between rankings of top 200 physicists. Pearson Correlation near 0, showing low relation between PRB journal and Pantheon (in blue). Pearson Correlation near 1, showing a high relation between the PRL and RMP journals (in red). 
}
\label{fig:correlations}
\end{figure}

To examine the consistency of the physicist ranking in different contexts, we compared the Pantheon ranking with those derived from the Physical Review journals (Fig.~\ref{fig:correlations}). This analysis revealed a divergence: the rankings within specialized journals showed a low correlation with Pantheon's broad cultural rankings. In contrast, the two general physics journals, PRL and RMP, exhibited a strong positive correlation in their physicist rankings. This strong alignment indicates that these broader journals tend to prioritize a similar set of physicists, likely reflecting a shared purpose of covering foundational or widely influential research across the discipline.

\begin{figure}  \centering
    \includegraphics[width=\linewidth]{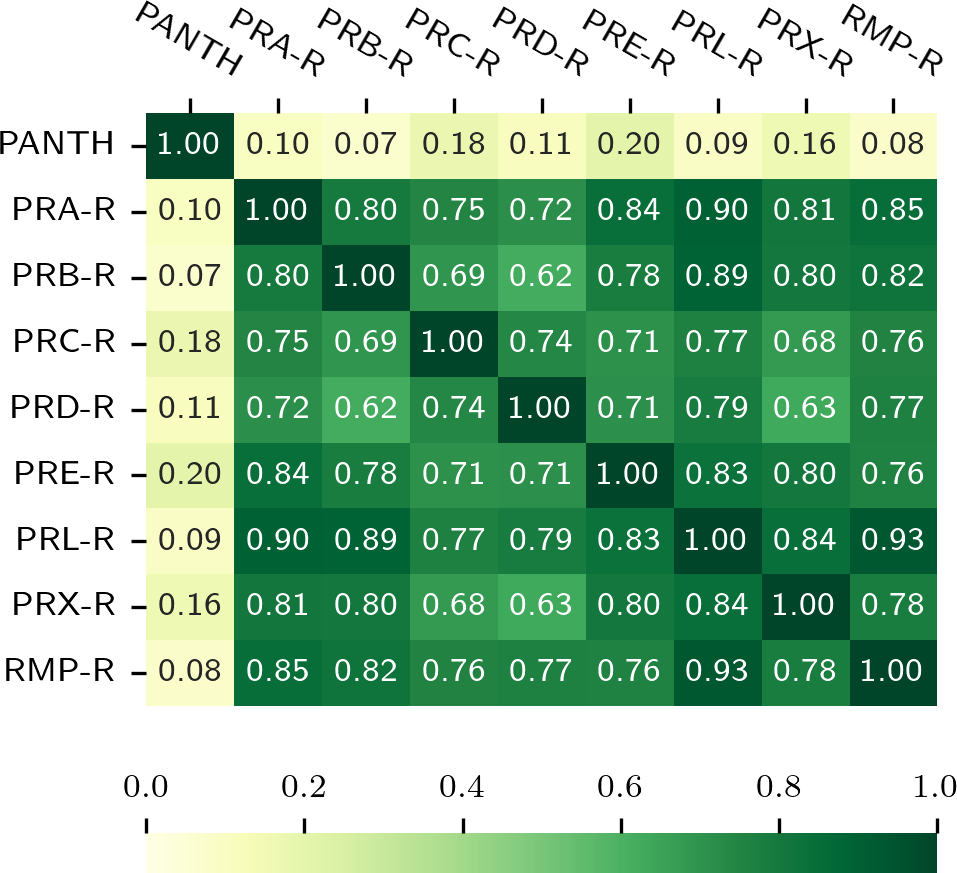}
    \caption{Pearson correlation between Pantheon and APS journals according to their top 200 physicists. 
    The correlation between Pantheon and the physics journals is low, but among the different journals, including the general ones, it is considerably higher.}
\label{fig:heatmap-relatives}
\end{figure}

These observations are quantitatively supported by the Pearson correlation coefficients presented in Fig.~\ref{fig:heatmap-relatives}. These coefficients measure the linear similarity between the Pantheon rankings and the relative rankings within APS journals. This relative ranking was necessary because the journals vary significantly in size and total word count. Using raw mention counts would be misleading. Therefore, physicist surnames were ranked according to their frequency within each specific journal, creating a normalized list. In the figure, the ``-R'' suffix (e.g., ``PRA-R'') denotes this normalized relative ranking, which can then be fairly compared to the Pantheon rankings.
The consistently low correlation values between Pantheon and the specialized journals, in addition to the high values between PRL and RMP, confirm the distinction between cultural impact and specialized academic citation patterns. These results indicate that general journals tend to have a more unified perspective on important physicists, while specialized journals reflect the specific interests of their respective subfields.

We also found that specialized journals like PRB and PRD were less similar in the number of physicists they mentioned compared to the more general journals. This is a logical result of their specialization; they focus on different areas within physics. Each journal tends to highlight the physicists most relevant to its
own specific topics. In contrast, general journals, by their very nature,
provide a broader spectrum of physics topics. An interesting case in point is PRX.
Although classified as a general physics journal, its relative novelty and
different publication history compared to established journals such as PRL and RMP
may contribute to its somewhat distinct correlation profile.
First, the relative novelty of PRX is shown in Table~\ref{table:dataset}, since its publication history is from 2012 to 2017, which is shorter than that of PRL (1959–2017) or RMP (1930–2017). Second, it has a different correlation profile, as shown in Fig.~\ref{fig:correlations}, where the Pearson correlation between PRL and RMP is very high (0.93), but the correlation of PRX with both is lower (0.84 with PRL and 0.78 with RMP).

Our analysis shows variations in how frequently notable physicists are mentioned
in different academic journals. These differences highlight the specific
thematic focus of specialized journals, where certain physicists are highly
relevant, versus the broader cultural recognition these physicists achieve, as
captured by the Pantheon project. 

\begin{table*} \begin{tabular}
{|c|c|c|c|c|c|c|c|c|c|} 
\hline
Physicist & Pantheon &PRA &PRB &PRC &PRD &PRE &PRL &PRX &RMP\\ 
 \hline \hline 
Curie & 3& 72& 11& 84& 53& 51& 27& 29& 38 \\
 \hline 
Einstein & 2& 12& 26& 41& 2& 13& 11& 12& 8 \\
 \hline 
Faraday & 6& 35& 31& 38& 60& 26& 33& 31& 41 \\
 \hline 
Hawking & 5& 92& 150& 148& 11& 130& 60& 76& 59 \\
 \hline 
Newton & 1& 48& 75& 37& 25& 31& 59& 53& 47 \\
 \hline 
Orsted & 9& 182& 186& -& 180& -& 187& - & - \\
 \hline 
Planck & 7& 25& 35& 50& 7& 5& 15& 23& 25 \\
 \hline 
Röntgen & 4& 153& 184& -& 179& -& 183& -& 181 \\
 \hline 
Rutherford & 10& 70& 77& 29& 57& 94& 56& 123& 77 \\
 \hline 
Volta & 8& 140& 134& 160& 158& 146& 160& 148& 173 \\
 \hline 
 \end{tabular}
\caption{The 10 most famous physicists and their relative ranking within each APS journal. Empty cells mean that there are no occurrences in the journal. It is clear that the most famous scientist, according to Pantheon, are not the highest ranked in the APS journals.}
\label{table:famous}
\end{table*}  

\begin{table*} \begin{tabular}
{|c|c|c|c|c|c|c|c|c|} 
\hline
Rank &PRA &PRB &PRC &PRD &PRE &PRL &PRX &RMP\\ 
 \hline \hline 
1 & Coulomb & Fermi & Coulomb & Higgs & Boltzmann & Fermi & 
Fermi & Fermi \\
 \hline 
2 & Bose & Coulomb & Fermi & Einstein & Chen & Coulomb & 
Dirac & Coulomb \\
 \hline 
3 & Fermi & Raman & Pauli &  Dirac & Landau  & Lee & 
Chen & Lee \\
 \hline 
4 & Rabi & Landau & Dirac & Lorentz & Langevin & Raman & 
Landau & Landau \\
 \hline 
5 & Bloch & Lee & Lee & Yukawa & Plank & Landau &
 Coulomb & Chen \\
 \hline 
6 & Raman & Chen & Born & Wilson & Lee & Chen & 
Bose & Dirac \\
 \hline 
7 & Stark & Dirac & Wigner & Planck & Rayleigh & Dirac & 
Lee & Anderson \\
 \hline 
8 & Born & Anderson & Chen & Feynman & Coulomb & Anderson & 
Raman & Einstein \\
 \hline 
9 & Wigner & Heisenberg & Landau & Schwarzschild & Maxwell & Bose & 
Bloch & Higgs \\
 \hline 
10 & Dirac & Bloch & Gamow & Fermi & Debye & Higgs & 
Pauli & Smith \\
 \hline 
 \end{tabular}
\caption{Famous top 10 physicists within each APS journal. This is a relative ranking, determined by the frequency of surnames mentioned within each specific journal's corpus. While researchers can recognize, to a greater or lesser extent, the influential figures across all of physics, this table highlights the specific set of foundational figures who are most prominent and frequently mentioned within each distinct community.}
\label{table:famous_per_journal}
\end{table*}  

 \section{Conclusions} \label{sec:conclusions}

Taking advantage of the large amounts of data accumulated by the American Physical Society over decades, complemented by corpora from Google Books, Twitter/X, and the Pantheon project, this study performed a quantitative comparison of eight physics journals (five specialized and three general). Our analysis reveals a duality in scientific communication; while all physics subfields are built upon a shared linguistic foundation, each possesses a unique and quantifiable ``fingerprint'' that distinguishes it.

This study demonstrates that the specialized corpus of physics journals follows the universal laws of statistical linguistics. This quantitative baseline, established by analyzing word frequencies and temporal rank diversity, provides the necessary foundation from which to measure the distinct linguistic fingerprints of each subfield, which we explored using the RBO distance and a classifier.
The first part of this baseline is that word rank distributions for all journals are similar, following a scale-free, Zipf-like structure. This finding shows that the highly specialized and technical language of physics is not a purely artificial construct but is governed by the same fundamental principles of efficiency and organization that shape natural human language (beyond Zipf's law). In the future, it would be interesting to perform similar analyzes with languages and communication systems that follow different principles~\cite{Ferrer-i-Cancho_2025}.

Secondly, the temporal rank diversity for small $N$-grams is approximated by a sigmoid curve across all journals. This universal shape reveals a common dynamic in scientific communication: a highly stable core vocabulary of fundamental concepts (low diversity at top ranks) coexists with a rapidly evolving ``research front'' of new terms and specialized vocabulary (high diversity at lower ranks). 
This two-regime structure and the higher temporal stability of high-frequency words align with previous studies, such as the core-vocabulary scaling observed by Petersen et al.~\cite{Petersen2012} and the temporal stability investigations by Altmann and collaborators~\cite{Gerlach2013}. Together, these shared statistical properties establish common linguistic foundations for all physics.

Moving beyond this shared baseline, the unique identities of the journal emerge in longer $N$-grams. We quantified these differences using the RBO distance, finding this method most revealing when restricted to content words. This approach filters out function words, isolating the specialized vocabularies that define the thematic focus of each journal and allowing for the identification of unique and common terms.

Using distinctive content word rankings, we developed an article classifier that shows the frequency of distinctive vocabulary is capable of categorizing scientific texts. A major strength of this approach is its transparency; rather than operating as a black box like many deep machine learning models, our method provides a mechanism where every classification decision can be traced back to the word level. Furthermore, in the broader context of computational linguistics, this method can function as a highly efficient feature selection step. Our algorithm could be used to preprocess massive corpora, reducing the dimensionality of the problem and extracting only the most informative vocabulary before feeding data into computationally expensive neural networks.

Finally, we compared the frequency of physicists' surnames in the journals against their general popularity ranking in the Pantheon. The results show a high correlation in mentions among interdisciplinary journals, medium correlations among disciplinary journals, and a very low correlation with Pantheon rankings, suggesting that "fame'' is highly contextual.

These results represent a modest step toward a deeper understanding of the evolution and communication of science~\cite{Wang2021}. We believe that this work demonstrates significant potential for applying statistical linguistics to large-scale datasets. A natural next step would be to extend this analysis to journals in other specific fields, such as chemistry, biology, or engineering, as well as to other interdisciplinary journals. Such research would enable comparisons within and among different scientific disciplines, helping to map their similarities and differences on a broader scale.

\section*{Acknowledgments} J. Flores and S. Sánchez collaborated in the initial stages of this investigation.
A. Morales provided the Twitter/X data.
C.P. acknowledges support from UNAM-PAPIIT IG101324, SECIHTI CBF-2025-I-1548, and UNAM PASPA--DGAPA.
C.P. acknowledges financial support from the Austrian Federal Ministry of Education, Science and Research via the Austrian Research Promotion Agency (FFG) through Project No. FO999921415 (Vanessa-QC) funded by the European Union--NextGenerationEU.

\section*{Data Availability} The data that support the findings of this article are not publicly available because they are owned by a third party and the terms of use prevent public distribution. The data are available from the authors upon reasonable request.

\bibliographystyle{utphys}
\bibliography{bibliography}
\end{document}